\documentclass[aps,prl,reprint,superscriptaddress,longbibliography,floatfix]{revtex4-2}
\usepackage{amsmath,amssymb,graphicx,bm}
\usepackage[colorlinks=true,linkcolor=blue,citecolor=blue,urlcolor=blue]{hyperref}
\graphicspath{{figures/}}

\def\be{\begin{equation}}
\def\ee{\end{equation}}
\def\bea{\begin{eqnarray}}
\def\eea{\end{eqnarray}}

\begin{document}

\title{Digital Adiabatic Doping of the Fermi--Hubbard Model}

\author{Dong Chen}
\affiliation{State Key Laboratory of Surface Physics, Institute of Nanoelectronics and Quantum Computing, and Department of Physics, Fudan University, Shanghai 200433, China}
\affiliation{Shanghai Qi Zhi Institute, AI Tower, Xuhui District, Shanghai 200232, China}
\affiliation{Shanghai Research Center for Quantum Sciences, Shanghai 201315, China}

\author{Xin-Xin Yang}
\affiliation{Shanghai Qi Zhi Institute, AI Tower, Xuhui District, Shanghai 200232, China}
\affiliation{State Key Laboratory of Surface Physics, Institute of Nanoelectronics and Quantum Computing, and Department of Physics, Fudan University, Shanghai 200433, China}

\author{Yangsen Ye}
\affiliation{Hefei National Research Center for Physical Sciences at the Microscale and School of Physical Sciences, University of Science and Technology of China, Hefei 230026, China}
\affiliation{Shanghai Research Center for Quantum Science and CAS Center for Excellence in Quantum Information and Quantum Physics, University of Science and Technology of China, Shanghai 201315, China}

\author{Xiaopeng Li}
\email[Corresponding author: ]{xiaopeng\_li@fudan.edu.cn}
\affiliation{State Key Laboratory of Surface Physics, Institute of Nanoelectronics and Quantum Computing, and Department of Physics, Fudan University, Shanghai 200433, China}
\affiliation{Shanghai Qi Zhi Institute, AI Tower, Xuhui District, Shanghai 200232, China}
\affiliation{Shanghai Research Center for Quantum Sciences, Shanghai 201315, China}
\affiliation{Hefei National Laboratory, University of Science and Technology of China, Hefei 230088, China}

\begin{abstract}
\endlinechar=32\relax
Preparing low-entropy states of the doped Fermi--Hubbard model remains a longstanding challenge, hindering access to the competing orders relevant to high-$T_c$ cuprates.

Digital quantum simulation offers a programmable and potentially fault-tolerant path into this low-energy regime.

Here, using the Derby--Klassen compact encoding, we develop a digital adiabatic protocol for doping a half-filled Mott insulator through local-potential modulation.

Matrix-product-state simulations demonstrate that moderate evolution times yield pronounced Luttinger-liquid signatures in a 196-site ring and antiphase stripe correlations on four-leg ladders up to $24\times4$ sites, reaching excitation energy densities $\lesssim 10^{-2}t$ (with hopping amplitude $t$).

For a $24\times24$ lattice at the classical simulation frontier, implementing this protocol requires $1693$ logical qubits and $7.4\times10^6$ non-Clifford T gates, a gate count two to three orders of magnitude below fault-tolerant benchmarks for RSA-2048 factoring and FeMoco quantum chemistry.

These results thus highlight the promise of fault-tolerant digital adiabatic evolution for probing strongly correlated quantum orders.
\end{abstract}

\maketitle
\setlength{\parskip}{0pt}
\raggedbottom
\endlinechar=32\relax

\begin{figure*}[t]
\includegraphics[width=0.9\textwidth]{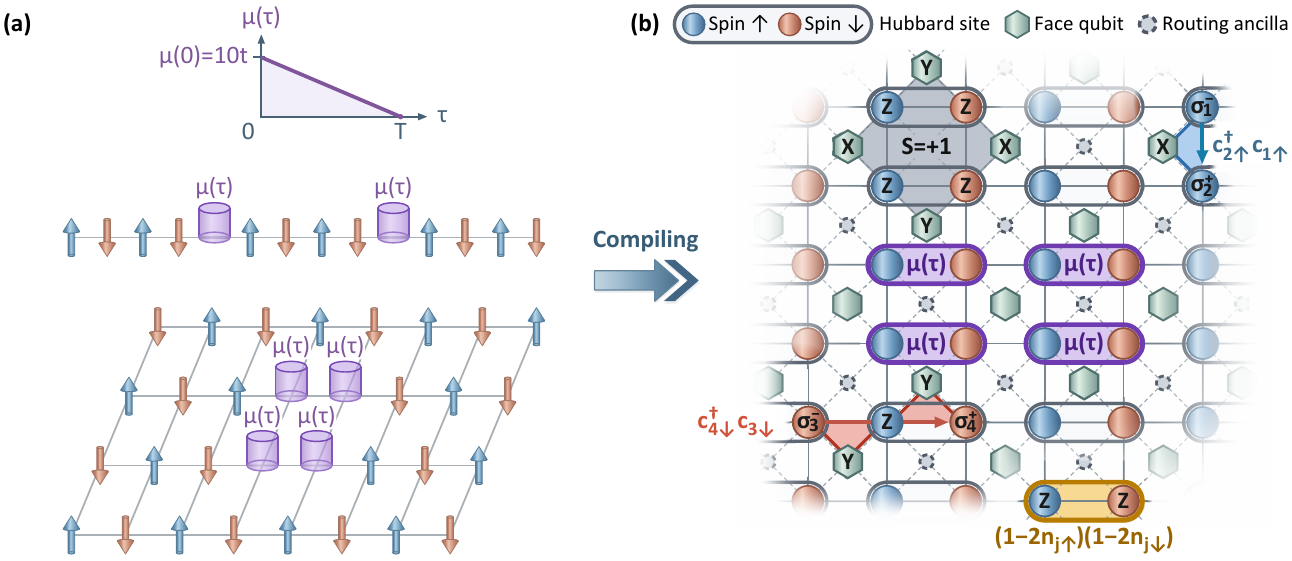}
\caption{Digital adiabatic doping of the Fermi--Hubbard model.

(a) Local-potential doping in 1D and 2D, with blue (orange) arrows denoting spin-up (spin-down) fermions.

A repulsive potential $\mu(\tau)$ (purple cylinders) initially pins holes at evenly spaced sites in 1D or a central $2\times2$ block per $8\times4$ cell in 2D; linearly ramping $\mu(\tau)$ from $10t$ to zero over time $T$ (top) delocalizes them into the antiferromagnetic Mott background.

(b) The Derby--Klassen encoding on a spin-mode lattice.

Each Hubbard site is represented by two adjacent qubits, together forming a spin-mode lattice (solid lines), with face qubits (green hexagons) enforcing fermionic anticommutation locally.

On planar superconducting grids, dashed links denote native two-qubit gates, and routing ancillas (dashed gray circles) act as SWAP relays for nonlocal gates such as the on-site interaction between the two spin-mode qubits of a Hubbard site; reconfigurable neutral-atom arrays dispense with both via local shuttling.

Purple capsules mark the pinned Hubbard sites where $\mu(\tau)$ acts.

The blue, red, and gold regions illustrate compiled vertical weight-3 hopping, horizontal weight-5 hopping, and on-site interaction terms as products of the operators shown on their supports, such as $\sigma_2^+ X \sigma_1^-$ for $c^\dagger_{2\uparrow}c_{1\uparrow}$ and $Z_{j\uparrow}Z_{j\downarrow}$ for $(1-2n_{j\uparrow})(1-2n_{j\downarrow})$.

Each plaquette centered on a routing ancilla, together with its four surrounding face qubits, hosts an eight-qubit stabilizer $S=+1$ defining the physical subspace, as exemplified by the gray diamond.}
\label{fig:overview}
\end{figure*}

\textit{Introduction.---} 
The microscopic mechanism underlying charge and spin orders in cuprates and their interplay with high-$T_c$ superconductivity remain open questions~\cite{Arovas2022}.

The doped two-dimensional Fermi--Hubbard model provides a minimal paradigm to test whether these phenomena emerge from hopping and on-site repulsion alone.

Ground-state studies indicate that the pure model favors stripes over $d$-wave superconductivity near optimal doping~\cite{Zheng2017,Qin2020}, whereas next-nearest-neighbor hopping can stabilize their coexistence~\cite{Jiang2019,XuScience2024}.

Finite-temperature calculations point to a magnetic origin of the cuprate pseudogap, which gives way to stripe order upon cooling~\cite{Xiao2023,Simkovic2024}.

Mapping out the complete phase diagram remains a formidable challenge, owing to the fermion sign problem in quantum Monte Carlo~\cite{Troyer2005} and entanglement growth in tensor-network methods~\cite{Schollwock2011}.

While analog quantum simulations with ultracold fermions in optical lattices have reached antiferromagnetic, pseudogap, and mixed-dimensional stripe regimes~\cite{Mazurenko2017,Hirthe2023,Bourgund2025,Xu2025,Chalopin2026,Kendrick2026}, accessing lower-temperature ordered phases and more general Hubbard models remains constrained by residual entropy, heating, and limited Hamiltonian tunability.\par

Digital quantum simulation~\cite{Stanisic2022,Nigmatullin2025,AlamWillow,AlamIon,Granet2025,Hartnett2026} offers versatile Hamiltonian control and systematically improvable accuracy, a prospect accelerated by recent fault-tolerant milestones on superconducting and neutral-atom processors~\cite{Google2025,Bluvstein2026}.

For ground-state preparation, digital adiabatic evolution~\cite{Wecker2015,Albash2018} admits a predetermined circuit, avoiding the variational optimization of hybrid algorithms~\cite{Tilly2022} and the initial-overlap bottleneck of spectral projection~\cite{Abrams1999,LinTong2020}.

A central challenge is to determine how slowly a many-body Hamiltonian must be varied to realize its low-energy physics.

While small or rapidly shrinking spectral gaps~\cite{Laumann2012,Lin2019} can make high-fidelity ground-state preparation demanding~\cite{Bauer2020,McArdle2020,Lee2023}, low-energy excitations that strongly suppress the global fidelity may have only a modest impact on physical observables.

How much adiabatic time then suffices to establish the characteristic correlations of the doped Fermi--Hubbard model, and what logical resources does this require?\par

In this Letter, we develop a digital adiabatic protocol that dopes a half-filled Mott insulator by initially confining holes to designated sites and smoothly ramping down the local pinning potential to release them.

Matrix-product-state (MPS) simulations of linear potential ramps yield pronounced Luttinger-liquid signatures in a 196-site ring at evolution time $T=100\hbar/t$ ($t$ denotes the nearest-neighbor hopping amplitude) and antiphase stripe correlations on four-leg ladders up to $24\times4$ sites at $T=50\hbar/t$, with excitation energy densities of order $10^{-2}t$ or below in both geometries.

Building long-range spin correlations scales favorably with $T$, as the correlation length grows linearly on the ring and rises steadily on the $24\times4$ ladder at larger bond dimensions.

Under the Derby--Klassen compact encoding~\cite{Derby2021,Jafarizadeh2025}, the time-dependent Hamiltonian maps onto bounded-weight Pauli operators with the adiabatic control realized purely via single-qubit $Z$ rotations. 

Taking $T=50\hbar/t$ as a representative ramp duration, we find that implementing this protocol on a $24\times24$ lattice at the classical simulation frontier requires $1693$ encoded logical qubits and $7.4\times10^6$ non-Clifford T gates, a gate count well below landmark fault-tolerant benchmarks for RSA-2048 factoring and FeMoco quantum chemistry.

We further evaluate the ground-state fidelity susceptibility along the adiabatic path to identify where the state reorganizes most rapidly, offering a guide for future nonlinear ramp optimization.\par

\textit{Digital adiabatic doping.---}
We consider the Fermi--Hubbard model with a spin-independent local pinning potential $\mu$ [Fig.~\ref{fig:overview}(a)],
\begin{align}
H(\mu)&=H_{\rm FH}+\mu\sum_{i\in\mathcal P}n_i,\nonumber\\
H_{\rm FH}&=-t\sum_{\langle ij\rangle,\sigma}(c^\dagger_{i\sigma}c_{j\sigma}+\mathrm{H.c.})
+U\sum_i n_{i\uparrow}n_{i\downarrow},
\label{eq:H}
\end{align}
where $c^\dagger_{i\sigma}$ creates a spin-$\sigma$ fermion on site $i$, $n_{i\sigma}=c^\dagger_{i\sigma}c_{i\sigma}$, $n_i=n_{i\uparrow}+n_{i\downarrow}$, $U>0$ is the on-site repulsion, and $\langle ij\rangle$ denotes nearest-neighbor bonds (isotropic in 2D).

For digital compilation, the Derby--Klassen compact encoding~\cite{Derby2021,Jafarizadeh2025,Nigmatullin2025} enables an efficient implementation of $H(\mu)$ on a quantum processor.

To render both hopping and on-site interactions spatially local, we assign adjacent spin-up and spin-down qubits to each Hubbard site, forming a spin-mode lattice [Fig.~\ref{fig:overview}(b)].

Ancillary face qubits are then placed on alternating plaquettes of this lattice to preserve fermionic anticommutation relations.

Each remaining plaquette of this spin-mode lattice, together with its four neighboring face qubits, supports an eight-qubit stabilizer $S$ enforcing the fermionic loop identity [shaded diamond in Fig.~\ref{fig:overview}(b)].

The routing ancillas and fixed couplers shown in Fig.~\ref{fig:overview}(b) are needed only on planar superconducting grids and can be omitted in reconfigurable neutral-atom arrays via qubit shuttling.

All parity-preserving terms are thereby mapped onto local, bounded-weight Pauli operators,
\begin{equation}
\begin{gathered}
c^\dagger_{i\sigma}c_{j\sigma}\mapsto\sigma^+_{i\sigma} P_{ij} \sigma^-_{j\sigma},\qquad
n_{i\sigma}\mapsto\tfrac{1}{2}(1+Z_{i\sigma}),\\[2pt]
P_{ij}=X_f\;\text{(vertical)}\quad\text{or}\ 
-Y_{f_1} Z_m Y_{f_2}\;\text{(horizontal)},
\end{gathered}
\label{eq:dk}
\end{equation}
where $\sigma^\pm_{i\sigma}=(X_{i\sigma}\pm iY_{i\sigma})/2$ and $Z_{i\sigma}$ act on these spin-mode qubits, $X_f$ and $Y_{f_{1,2}}$ act on adjacent face qubits along the hopping path, and $Z_m$ acts on the intervening opposite-spin qubit.

From Eq.~(\ref{eq:dk}), the on-site interaction $U n_{i\uparrow}n_{i\downarrow}$ maps to a two-qubit $Z_{i\uparrow}Z_{i\downarrow}$ coupling plus single-qubit $Z$ terms, and the pinning potential becomes $\frac{\mu(\tau)}{2}\sum_{i\in\mathcal P}(Z_{i\uparrow}+Z_{i\downarrow})$ (up to a constant), merging directly into those single-qubit terms.

Crucially, the common $+1$ eigenspace of all stabilizers is strictly isomorphic to the original fermionic Fock space~\cite{Derby2021}.

The encoded qubit Hamiltonian and $H(\mu)$ therefore share identical energy spectra and unitary dynamics, allowing us to benchmark the ideal adiabatic evolution by simulating the fermionic Hamiltonian $H(\mu)$ directly below.\par

To prepare a doped state of $N_e$ fermions on $N_s$ sites (hole doping $\delta=1-N_e/N_s$), we initially apply the local pinning potential to a subset $\mathcal P$ of $N_s-N_e$ sites.

At strong initial pinning $\mu(0)=10t$, these pinned sites are nearly emptied (occupation below $10^{-2}$ for $U=4t$), leaving the remaining sites in a half-filled antiferromagnetic Mott-insulating ground state [Fig.~\ref{fig:overview}(a)].

Unlike the doped regime, this initial state admits modest-depth digital preparation via adiabatic evolution from decoupled dimers or staggered-field product states~\cite{Wecker2015}, or via shallow variational circuits~\cite{Cade2020,Stanisic2022}.

We therefore start directly from this initial state and restrict our numerical simulation and resource estimation below to the adiabatic doping.

To minimize large-scale charge transport, we place $\mathcal P$ at sites of reduced electron density in the target state so that the initial and final charge profiles closely match.

A similar approach was also proposed for adiabatic preparation in optical lattices~\cite{Trebst2006}.

Linearly ramping $\mu(\tau)=10t(1-\tau/T)$ to zero over an adiabatic time $T$ smoothly restores $H_{\rm FH}$ at target particle filling and lattice geometry.

Throughout our simulations, we fix $U=4t$ and benchmark each prepared state under $H_{\rm FH}$ via its excitation energy density and spin--charge correlations.\par

\begin{figure}[!t]
\includegraphics[width=0.93\columnwidth]{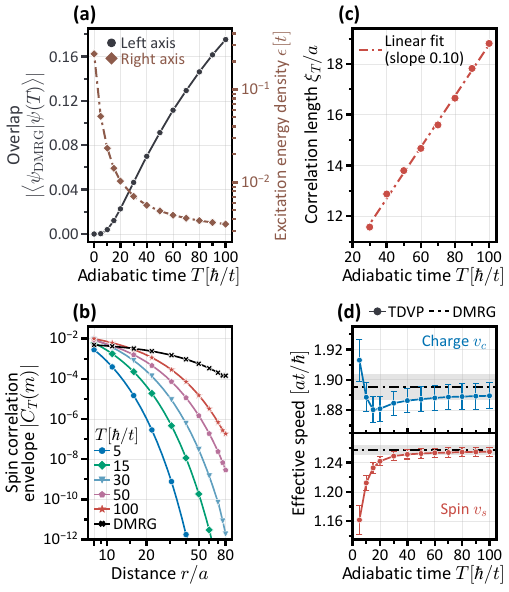}
\caption{Adiabatically prepared states of a doped Hubbard ring of $L=196$ sites ($\delta=1/7$, $U=4t$, antiperiodic boundary condition $c_{j+L,\sigma}=-c_{j,\sigma}$).

(a) Overlap amplitude $|\langle\psi_{\mathrm{DMRG}}|\psi(T)\rangle|$ (circles, left axis) and excitation energy density $\epsilon(T)$ (diamonds, logarithmic right axis) versus adiabatic time $T$.

(b) Peak envelopes of the equal-time spin correlation $|C_T(m)|$ versus $r/a$ ($r=ma$) for five ramp times, compared with the DMRG ground state (crosses).

(c) Spin correlation length $\xi_T$ from Eq.~(\ref{eq:ringcutoff}) over $10\le m\le80$, with a linear fit (dash-dot line) over $30\le Tt/\hbar\le100$.

(d) Effective charge ($v_c$, top) and spin ($v_s$, bottom) velocities extracted from the phase-imprint density responses $\delta\langle n_j\rangle$ and $\delta\langle S_j^z\rangle$, compared with DMRG ground-state values (dash-dot lines); error bars and shaded bands denote one standard deviation across the different fits.}
\label{fig:1d}
\end{figure}

\textit{Luttinger-liquid behavior in one dimension.---}
In 1D, the doped repulsive Fermi--Hubbard model realizes a gapless Luttinger liquid characterized by algebraically decaying spin correlations and separated collective charge and spin excitations~\cite{Schulz1990,Essler2010}.

In such a critical phase, long-wavelength excitations can sharply suppress the ground-state overlap while barely raising the energy density.

The Luttinger liquid thus offers a stringent benchmark for testing how faithfully finite-time adiabatic doping captures both static correlations and collective dynamics.\par

We consider a Hubbard ring of $L=196$ sites ($N_\uparrow=N_\downarrow=84$, $\delta=1/7$), the largest system accessible to our simulations.

Antiperiodic boundary conditions ($c_{j+L,\sigma}=-c_{j,\sigma}$) are imposed to ensure a unique spin-singlet ($S=0$) ground state.

At this doping, periodically applying the initial pinning potential to every seventh site divides the ring into 28 nearly decoupled half-filled six-site segments.

Starting from the density-matrix renormalization group (DMRG) ground state of $H(10t)$, we evolve the MPS via the time-dependent variational principle (TDVP)~\cite{Schollwock2011,Haegeman2016}, retaining up to 800 $\mathrm{SU}(2)$ multiplets [see Supplemental Material (SM)~\cite{SM} for details].

We compare the final state $|\psi(T)\rangle$ with the DMRG ground state $|\psi_{\mathrm{DMRG}}\rangle$ of $H_{\mathrm{FH}}$ by evaluating the overlap amplitude $|\langle\psi_{\mathrm{DMRG}}|\psi(T)\rangle|$ and the excitation energy density
\begin{equation}
 \epsilon(T)=\frac{\langle\psi(T)|H_{\rm FH}|\psi(T)\rangle-E_{\rm ref}}{N_s},
 \label{eq:energy}
\end{equation}
where $E_{\mathrm{ref}}$ is the corresponding ground-state energy. 

The excitation energy density decreases from $\sim0.24t$ for a sudden release to $\sim0.003t$ at $T=100\hbar/t$, although the overlap amplitude reaches only $0.17$ [Fig.~\ref{fig:1d}(a)].\par

To characterize how critical correlations develop, we evaluate the equal-time spin correlation $C_T(m)=L^{-1}\sum_j\langle\mathbf{S}_j\!\cdot\!\mathbf{S}_{j+m}\rangle_T$ at distance $r=ma$, where $a$ is the lattice spacing and $\mathbf{S}_j=\frac{1}{2}\sum_{\alpha,\beta}c_{j\alpha}^{\dagger}\boldsymbol{\sigma}_{\alpha\beta}c_{j\beta}$ is the local spin operator (with Pauli matrices $\boldsymbol{\sigma}$).

As shown in Fig.~\ref{fig:1d}(b), at short ramp times, nonadiabatic excitations exponentially suppress long-range correlations; as $T$ increases, the peak envelope of $|C_T(m)|$ steadily extends outward and progressively approaches the algebraic decay of the Luttinger-liquid ground state.

To quantify the spatial range over which this critical power law is established, we fit $C_T(m)$ to the asymptotic Luttinger-liquid correlator~\cite{Schulz1990,Essler2010} with an exponential cutoff,
\begin{equation}
 C_T(m)\simeq e^{-ma/\xi_T}
 \left[\frac{B_T}{m^2}
 +A_T\frac{\cos(2k_Fma)\sqrt{\ln m}}{m^{1+K_\rho}}\right],
 \label{eq:ringcutoff}
\end{equation}
where $\xi_T$ is the effective spin correlation length, and $A_T, B_T$ are fit amplitudes.

We fix $2k_Fa=6\pi/7$ according to the filling and the Luttinger parameter $K_\rho=0.797$ extracted from the DMRG ground state (see SM~\cite{SM} for fitting details).

Over $30\le Tt/\hbar\le100$, $\xi_T$ grows linearly with $T$ [Fig.~\ref{fig:1d}(c)], showing that the evolution time required to establish critical spin correlations scales favorably with distance.\par

Beyond static correlations, a hallmark dynamical signature of a Luttinger liquid is spin--charge separation~\cite{Vijayan2020}.

To probe this phenomenon, we apply a weak spin-up Gaussian phase imprint $\exp[-i\sum_j\theta_j n_{j\uparrow}]$ to each prepared state, generating a local spin-up current without perturbing the initial density (see SM~\cite{SM} for probe details).

Under subsequent evolution governed by $H_{\rm FH}$, the induced charge ($\delta\langle n_j\rangle$) and spin ($\delta\langle S_j^z\rangle$) wave packets cleanly separate.

As shown in Fig.~\ref{fig:1d}(d), the charge velocity $v_c$ remains close to its DMRG ground-state value across all ramp durations.

In contrast, the spin velocity $v_s$ is initially softened by nonadiabatic excitations and reaches a plateau only for $T\gtrsim30\hbar/t$, beyond which both $v_c$ and $v_s$ agree quantitatively with DMRG references within uncertainty.

Even at low global overlap and finite correlation range, adiabatic doping faithfully reproduces the low-energy collective dynamics of the Luttinger liquid.\par

\begin{figure}[!tp]
\includegraphics[width=0.92\columnwidth]{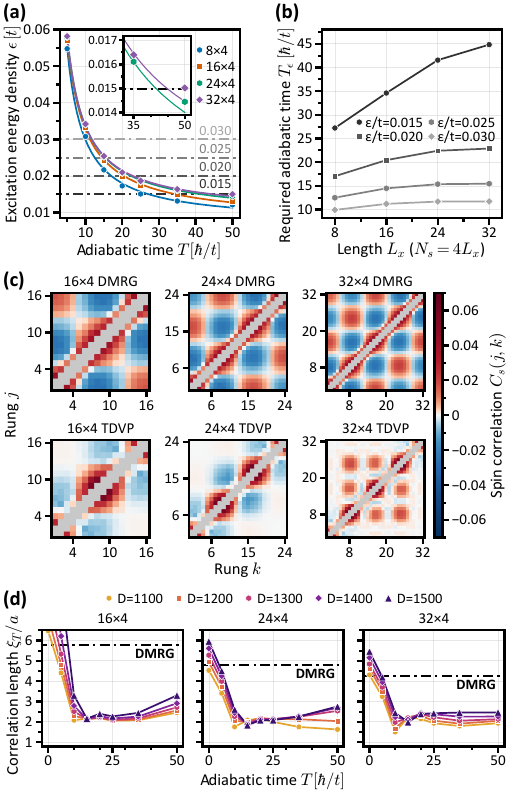}
\caption{Adiabatically prepared states of open $L_x\times4$ Hubbard ladders ($L_x=8,16,24,32$, $\delta=1/8$, $U=4t$) benchmarked against $D=8000$ DMRG ground states.

(a) Excitation energy density $\epsilon(T)$ from $D=1500$ TDVP (symbols) and fitted curves, with the inset highlighting $L_x=24$ and $32$ near $\epsilon=0.015t$.

(b) Fitted adiabatic time $T_\epsilon$ required to reach the four target energy densities marked by horizontal dash-dot lines in (a), plotted against $L_x$.

(c) Rung-averaged staggered spin correlations $C_s(j,k)$ [Eq.~(\ref{eq:spin})] for $L_x=16,24,32$ (left to right), comparing DMRG (top) with $D=1500$ TDVP at $T=50\hbar/t$ (bottom).

Red (blue) indicates in-phase (antiphase) antiferromagnetic domains, and pairs with $|j-k|<2$ are masked in gray.

(d) Inner-leg connected spin correlation length $\xi_T/a$ for $L_x=16,24,32$ across five TDVP bond dimensions $D$, compared with DMRG values (dash-dot lines).}
\label{fig:2d}
\end{figure}

\textit{Stripe correlations on four-leg ladders.---}
In 2D, the doped Fermi--Hubbard model near $\delta=1/8$ may host a prominent stripe phase, where period-$8a$ charge stripes act as antiphase domain walls separating $\pi$-shifted antiferromagnetic domains, giving rise to a spin modulation of period $16a$~\cite{White2003,Zheng2017}.

This stripe order is intrinsically fragile.

Competing stripe periods and uniform states lie within $10^{-2}t$ per site in energy~\cite{Zheng2017,Qin2020}, and the antiphase spin correlation could melt upon slight amount of heating~\cite{Xiao2023}.

Genuine antiphase stripes in isotropic lattices remain experimentally inaccessible, making their preparation a pivotal test of our adiabatic doping protocol.\par

We study open $L_x\times4$ ladders ($L_x=8,16,24,32$) at $\delta=1/8$ with a central $2\times2$ pinning block per $8\times4$ unit cell [Fig.~\ref{fig:overview}(a)], aligning the initial holes with the period-8 charge pattern while leaving antiphase domain walls to emerge dynamically.

Due to the high computational cost of real-time MPS evolution in quasi-2D geometries, we restrict the bond dimension in TDVP simulations to $D \leq 1500$ and benchmark the dynamically prepared states against DMRG ground states obtained with $D=8000$ (numerical details in SM~\cite{SM}).

For all ladder lengths, the excitation energy density $\epsilon(T)$ drops rapidly with adiabatic time $T$ [Fig.~\ref{fig:2d}(a)], falling to $\lesssim0.015t$ by $T=50\hbar/t$.

\begin{figure}[!ht]
\begin{minipage}[t]{0.485\textwidth}
\centering
\includegraphics[width=1.0\linewidth]{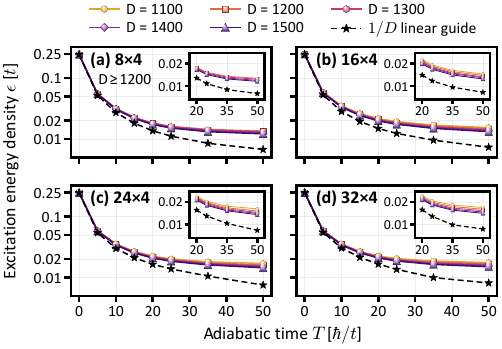}
\caption{Bond-dimension convergence of $\epsilon(T,D)$ for open $L_x\times4$ ladders [(a)~$8\times4$, (b)~$16\times4$, (c)~$24\times4$, (d)~$32\times4$; $\delta=1/8$, $U=4t$] relative to $D=8000$ DMRG references.

Solid curves show TDVP data for $D=1100$--$1500$ ($D=1200$--$1500$ for $8\times4$; logarithmic scale; insets zoom into $20\le Tt/\hbar\le50$ on a linear scale), decreasing monotonically with $D$ for all $T>0$.

The dashed curve with stars marks the $1/D\to0$ linear-fit intercept over the plotted bond dimensions, shown solely as an indicative guide rather than a controlled infinite-$D$ extrapolation.}
\label{fig:em_energy}
\end{minipage}\hfill%
\begin{minipage}[t]{0.485\textwidth}
\centering
\includegraphics[width=0.9\linewidth]{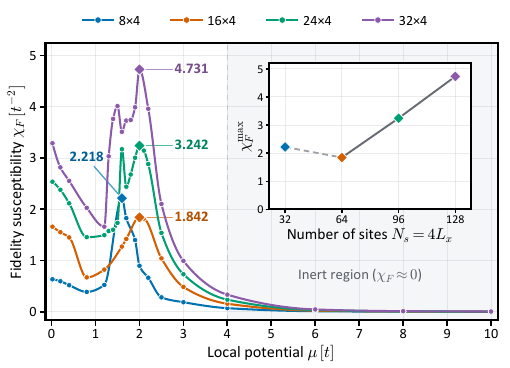}
\caption{Ground-state fidelity susceptibility $\chi_F$ [Eq.~(\ref{eq:chi})] along the adiabatic path for $L_x\times4$ ladders ($L_x=8,16,24,32$, $\delta=1/8$, $U=4t$).

Circles show results evaluated by centered finite-difference overlaps of $D=8000$ DMRG ground states ($\delta\mu=0.02t$), connected by smooth curves as guides to the eye.

Diamonds mark the primary peaks $\chi_F^{\max}$ (labeled), which are plotted versus total site number $N_s=4L_x$ in the inset.}
\label{fig:fidelity}
\end{minipage}
\end{figure}

Varying the bond dimension over $D=1100$--$1500$ further shows that $\epsilon(T)$ decreases monotonically with $D$ across all sizes (see End Matter, Fig.~\ref{fig:em_energy}), indicating that the $D=1500$ values serve as conservative upper bounds on the exact excitation energy density.

Down to $\epsilon=0.015t$, the ramp time $T_\epsilon$ required to reach a given $\epsilon$ increases only moderately with ladder length [Fig.~\ref{fig:2d}(b)].\par

Since the pinning potential already seeds a period-8 hole modulation (see SM~\cite{SM}), we diagnose genuine stripe order via the rung-averaged staggered spin correlation,
\begin{equation}
 C_s(j,k)=\frac{(-1)^{j-k}}{4}\sum_{y=1}^4
 \langle\mathbf{S}_{j,y}\cdot\mathbf{S}_{k,y}\rangle,
 \label{eq:spin}
\end{equation}
where $j$ and $k$ index rungs along the ladder; positive (red) and negative (blue) values indicate that rungs $j$ and $k$ belong to in-phase and $\pi$-shifted antiferromagnetic domains, respectively [Fig.~\ref{fig:2d}(c)].

Up to $24\times4$, the $T=50\hbar/t$ states qualitatively reproduce the checkerboard antiphase pattern of the DMRG ground state [Fig.~\ref{fig:2d}(c)].

In particular, $C_s$ reverses sign across a single hole stripe and recovers its phase across two stripes, establishing the full period-16 spin modulation.

On $32\times4$, by contrast, sign reversal across neighboring domains has not yet emerged by $T=50\hbar/t$ at $D=1500$.

As with the excitation energy density, this suppression of long-range antiphase correlations at larger $L_x$ is primarily attributed to the finite TDVP bond dimension.\par

To test this bond-dimension dependence, we extract a spin correlation length $\xi_T$ from connected spin correlators at equivalent stripe-phase positions along the two inner legs [Fig.~\ref{fig:2d}(d); details in SM~\cite{SM}].

For $T\le15\hbar/t$, rapid hole release disrupts the antiferromagnetic correlations of the Mott background, driving $\xi_T$ sharply below the DMRG reference.

For longer ramps ($T\ge20\hbar/t$), $\xi_T$ climbs steadily back toward this reference on $16\times4$ for all tested $D$.

On $24\times4$, by contrast, $\xi_T$ remains suppressed at smaller $D$ (as observed on $32\times4$ for all accessible $D$), yet exhibits a pronounced upturn at larger $D$.

This crossover confirms that finite-$D$ entanglement truncation curtails correlation growth, suggesting that bond dimensions beyond our numerical reach would capture both the steady growth of $\xi_T$ with $T$ and the period-16 spin modulation on $32\times4$ [Fig.~\ref{fig:2d}(c)].\par

\textit{Logical resource estimates.---}
For hardware implementation, the Derby--Klassen encoding layout maps natively onto planar superconducting grids~\cite{Google2023,Google2025} and reconfigurable neutral-atom arrays~\cite{Evered2023,Evered2025,Bluvstein2026} with linear $\mathcal{O}(N_s)$ qubit scaling.

To execute our protocol on an open $24\times24$ lattice, a scale at the classical simulation frontier~\cite{Chen2026}, the encoding requires $1693$ logical qubits, plus $540$ routing ancillas on fixed superconducting grids.

Guided by the $24\times4$ ladder results, we take $T=50\hbar/t$ as a representative ramp duration and discretize the evolution into $500$ symmetric second-order Trotter steps ($\Delta\tau=0.1\hbar/t$).

Such a modest step size is well motivated because Trotter errors in digital adiabatic evolution tend to self-cancel rather than accumulate with $T$~\cite{Lu2026}, while determining the optimal $\Delta\tau$ is left for future study.

With T-count compression techniques such as Hamming-weight phasing~\cite{Kivlichan2020,Sanders2020,Kan2025} and plaquette decomposition~\cite{Campbell2022}, compiling this ramp requires $7.4\times10^6$ non-Clifford T gates, the dominant cost in fault-tolerant architectures (see SM~\cite{SM}).

This T-gate budget lies two to three orders of magnitude below recent resource estimates for RSA-2048 factoring~\cite{Gidney2021,Gidney2025} and FeMoco quantum chemistry~\cite{Lee2021,Low2025}, indicating that observing genuine stripe order may be far more accessible than those applications.

Moreover, given that low-overhead quantum LDPC architectures~\cite{Bravyi2024,Xu2024,Yoder2025} combined with magic-state cultivation or compact distillation~\cite{Gidney2024,Xu2026} can suppress logical T-gate error rates to $10^{-9}$ or below, high-fidelity execution of this digital evolution appears feasible on emerging fault-tolerant processors.\par

\textit{Conclusion and outlook.---}
We have shown that digital adiabatic doping of a half-filled Mott insulator captures the hallmark low-energy physics of the doped Fermi--Hubbard model with modest evolution times and realistic fault-tolerant resources.

Simple linear ramps recover Luttinger-liquid behavior in one dimension and antiphase stripes on four-leg ladders.

The adiabatic time required to establish long-range spin correlations scales favorably with distance in both geometries, underscoring the viability of large-scale adiabatic state preparation.

Moreover, bond-dimension scaling shows that classical entanglement truncation, rather than a breakdown of adiabaticity, curtails correlation growth on longer ladders.

Therefore, we anticipate that implementing this protocol on quantum hardware will sustain stronger, longer-range stripe correlations.\par

Further reductions in circuit depth and nonadiabatic excitations can be achieved with nonlinear ramps guided by the fidelity susceptibility (End Matter, Fig.~\ref{fig:fidelity}) and tailored Trotter step sizes.

These adiabatically prepared states can initialize quantum phase estimation or spectral filtering~\cite{Abrams1999,LinTong2020} to yield higher-fidelity ground states and resolve tiny energy splittings between closely competing phases.

Real-time evolution of these states also allows direct measurements of single-particle spectra and dynamical spin--charge responses~\cite{Rall2020,Tong2021,Wang2024,Clinton2024,Bishop2025}.

Relying solely on programmable local pinning potentials, our protocol extends directly to more realistic Hubbard models incorporating next-nearest-neighbor hopping, extended interactions, and multiple orbitals~\cite{BaySmidt2025,Kan2025}, which are prime candidates for capturing $d$-wave superconductivity in cuprates.

Taken together, our results highlight fault-tolerant digital adiabatic evolution as a viable and versatile approach to exploring strongly correlated quantum matter beyond classical reach.\par

\endlinechar=13\relax
\textit{Acknowledgments.---}We are indebted to Peter Zoller for valuable suggestions and thank Liyang Qiu, Shuaifan Cao, and Xinyang Yu for helpful discussions. This work is supported by  the National Program on Key Basic Research Project of China (Grant No.~2021YFA1400900), the Innovation Program for Quantum Science and Technology of China (Grant No.~2024ZD0300100), the National Science Foundation of China (Grant No.~12404575),  and the Shanghai Municipal Science and Technology Major Project (Grant Nos.~26LZ0500100, 25TQ003, 24LZ1400900, and 24DP2600100).

\makeatletter
\def\bibsection{\par\begingroup\baselineskip12\p@\bib@device{\hsize}{72\p@}\endgroup\nobreak\@nobreaktrue\addvspace{5\p@}}
\makeatother
\bibliography{references}

\clearpage
\onecolumngrid
\begin{center}
{\large\bfseries End Matter}
\end{center}
\vspace{-1.8ex}
\endlinechar=32\relax

\vspace{-1.6ex}
\twocolumngrid

\textit{TDVP bond-dimension convergence.---}
To assess entanglement-truncation effects in quasi-2D real-time MPS evolution, we vary the TDVP bond dimension across $D=1100$--$1500$ ($D=1200$--$1500$ on $8\times4$) for all four ladders $L_x=8,16,24,32$.

Figure~\ref{fig:em_energy} plots $\epsilon(T,D)$ relative to the $D=8000$ DMRG references.

Whereas all tested bond dimensions agree closely at $T=0$, for every finite ramp $T>0$ and every length $\epsilon(T,D)$ decreases strictly monotonically with $D$, with the spread widening slightly at larger $L_x$ and $T$ (insets).

The $D=1500$ curves in Fig.~\ref{fig:2d}(a) thus act as conservative upper bounds on the exact infinite-$D$ excitation energy density.

Because finite-$D$ real-time MPS truncation errors need not follow an exact $1/D$ asymptote over a restricted bond-dimension window, the dashed $1/D\to0$ linear-fit intercepts in Fig.~\ref{fig:em_energy} serve purely as an indicative guide, pointing to $\epsilon(50\hbar/t)<10^{-2}t$ as truncation error is reduced.\par

\textit{Fidelity susceptibility along the adiabatic path.---}
The real-time simulations in the main text employ a uniform linear ramp, without adapting the sweep rate to where the ground state changes most rapidly.

To locate these sensitive regions, we consider the fidelity susceptibility $\chi_F(\mu)$, also the diagonal component of the quantum metric along $\mu$~\cite{You2007,Zanardi2007}, which is defined through the leading overlap expansion,
\begin{equation}
|\langle\psi_0(\mu)|\psi_0(\mu+\delta\mu)\rangle|
=1-\frac{1}{2}\chi_F(\mu)\,\delta\mu^2+\mathcal{O}(\delta\mu^4),
\label{eq:chi}
\end{equation}
where $|\psi_0(\mu)\rangle$ is the instantaneous ground state of $H(\mu)$ in the fixed particle-number sector.

By capturing how rapidly $|\psi_0(\mu)\rangle$ rotates in Hilbert space as $\mu$ varies, $\chi_F(\mu)$ serves as an indicator of quantum phase transitions and identifies where adiabaticity is most fragile.\par

We evaluate $\chi_F(\mu)$ using DMRG ground states with $D=8000$ and $\delta\mu=0.02t$, as shown in Fig.~\ref{fig:fidelity} (details in SM~\cite{SM}).

Across all ladder sizes, $\chi_F(\mu)$ remains negligible in the strongly pinned regime ($\mu\gtrsim4t$) before developing a prominent peak near $\mu\approx1.6$--$2.0t$ whose height grows nearly extensively for $L_x\ge16$ (inset).

This peak identifies the region of most rapid ground-state reorganization as the pinned holes are released, and also suggests the incipient transition from the antiferromagnetic Mott insulator into the stripe phase.

Guided by this profile, a widely used nonlinear ramp~\cite{Rezakhani2009,Bukov2019,Albash2018} sets $|\dot{\mu}|\propto1/\sqrt{\chi_F}$ to keep the ground-state rotation rate uniform along the path, sweeping rapidly across the inert regime and concentrating evolution time where $\chi_F$ peaks.

Although $\chi_F(\mu)$ is classically intractable on larger 2D lattices, this ladder profile still offers a heuristic guide for tailoring ramps to lower excitation energy densities and strengthen long-range stripe correlations at fixed $T$.

We leave such optimization to future work.\par

\endlinechar=13\relax
\end{document}


\title{Supplemental Material for ``Digital Adiabatic Doping of the Fermi--Hubbard Model''}

\author{Dong Chen}
\affiliation{State Key Laboratory of Surface Physics, Institute of Nanoelectronics and Quantum Computing, and Department of Physics, Fudan University, Shanghai 200433, China}
\affiliation{Shanghai Qi Zhi Institute, AI Tower, Xuhui District, Shanghai 200232, China}
\affiliation{Shanghai Research Center for Quantum Sciences, Shanghai 201315, China}

\author{Xin-Xin Yang}
\affiliation{Shanghai Qi Zhi Institute, AI Tower, Xuhui District, Shanghai 200232, China}
\affiliation{State Key Laboratory of Surface Physics, Institute of Nanoelectronics and Quantum Computing, and Department of Physics, Fudan University, Shanghai 200433, China}

\author{Yangsen Ye}
\affiliation{Hefei National Research Center for Physical Sciences at the Microscale and School of Physical Sciences, University of Science and Technology of China, Hefei 230026, China}
\affiliation{Shanghai Research Center for Quantum Science and CAS Center for Excellence in Quantum Information and Quantum Physics, University of Science and Technology of China, Shanghai 201315, China}

\author{Xiaopeng Li}
\email[Corresponding author: ]{xiaopeng_li@fudan.edu.cn}
\affiliation{State Key Laboratory of Surface Physics, Institute of Nanoelectronics and Quantum Computing, and Department of Physics, Fudan University, Shanghai 200433, China}
\affiliation{Shanghai Qi Zhi Institute, AI Tower, Xuhui District, Shanghai 200232, China}
\affiliation{Shanghai Research Center for Quantum Sciences, Shanghai 201315, China}
\affiliation{Hefei National Laboratory, University of Science and Technology of China, Hefei 230088, China}

\maketitle
\setlength{\parskip}{0pt}
\raggedbottom
\tableofcontents
\vspace{1.2em}
\endlinechar=32\relax

\section{Derby--Klassen Encoding on the Spin-Mode Lattice}
\label{sec:dk}

In this section, we give a self-contained derivation of the Derby--Klassen compact encoding~\cite{Derby2021,Jafarizadeh2025} on the spin-mode lattice used in the main text, explicitly establishing the sign structure of the vertical and horizontal hopping operators, the eight-qubit plaquette stabilizers, and the absence of spurious magnetic flux on every physical Hubbard plaquette.\par

\subsection{Majorana operator representation}

Consider a $L_x \times L_y$ square lattice of spin-$\tfrac{1}{2}$ fermions.

Placing the spin-up and spin-down modes of each physical site $(x,y)$ side by side along the horizontal axis produces a $2L_x \times L_y$ spin-mode lattice with integer coordinates $(u,v)$, where
\begin{equation}
  (x,y,\uparrow) \leftrightarrow (2x, y), \qquad
  (x,y,\downarrow) \leftrightarrow (2x+1, y).
  \label{eq:mode_coords}
\end{equation}

On this mode grid, vertical nearest-neighbor hopping of a given spin connects adjacent vertices $(u,v) \leftrightarrow (u,v+1)$ (distance 1), whereas horizontal nearest-neighbor hopping of a given spin connects next-nearest vertices $(u,v) \leftrightarrow (u+2,v)$ (distance 2), skipping over the intervening opposite-spin mode $m=(u+1,v)$.\par

For each fermionic mode $j=(u,v)$, we introduce two Hermitian Majorana operators
\begin{equation}
  \gamma_j = c_j + c_j^\dagger, \qquad
  \bar\gamma_j = -i(c_j - c_j^\dagger),
  \label{eq:majorana_def}
\end{equation}
satisfying $\{\gamma_j,\gamma_k\}=\{\bar\gamma_j,\bar\gamma_k\}=2\delta_{jk}$ and $\{\gamma_j,\bar\gamma_k\}=0$, so that $c_j=\tfrac{1}{2}(\gamma_j+i\bar\gamma_j)$ and $c_j^\dagger=\tfrac{1}{2}(\gamma_j-i\bar\gamma_j)$.

The even fermionic algebra is generated by the Hermitian vertex and oriented edge operators~\cite{Derby2021},
\begin{equation}
  V_j = -i\gamma_j\bar\gamma_j = 1 - 2n_j, \qquad
  E_{jk} = -i\gamma_j\gamma_k = -E_{kj} \quad (j\neq k),
  \label{eq:VE_def}
\end{equation}
which obey $V_j^2 = E_{jk}^2 = 1$ together with the algebraic relations:
\begin{enumerate}
  \item $\{V_j, E_{jk}\} = \{V_k, E_{jk}\} = 0$, and $[V_m, E_{jk}] = 0$ for $m \notin \{j,k\}$;

  \item $\{E_{jk}, E_{kl}\} = 0$ for distinct $j,k,l$ (edges sharing one vertex anticommute), while $[E_{jk}, E_{lm}]=0$ for disjoint edges;

  \item Composite edge identity: for any intermediate vertex $m$,
  \begin{equation}
    E_{jl} = -i\gamma_j\gamma_l = i(-i\gamma_j\gamma_m)(-i\gamma_m\gamma_l) = i\,E_{jm}E_{ml};
    \label{eq:composite_edge}
  \end{equation}

  \item Loop identity: around any closed four-edge plaquette $j_1 \to j_2 \to j_3 \to j_4 \to j_1$,
  \begin{equation}
    E_{j_1 j_2} E_{j_2 j_3} E_{j_3 j_4} E_{j_4 j_1} = (-i)^4 \gamma_{j_1}\gamma_{j_2}^2\gamma_{j_3}^2\gamma_{j_4}^2\gamma_{j_1} = +1.
    \label{eq:loop_id}
  \end{equation}
\end{enumerate}\par

Using $\bar\gamma_j = i\gamma_j V_j$ and $\gamma_j\gamma_k = i E_{jk}$, any single-direction hopping operator $c_j^\dagger c_k$ ($j\neq k$) can be expressed directly in terms of $E_{jk}$, $V_j$, and $V_k$:
\begin{align}
  c_j^\dagger c_k
  &= \frac{1}{4}\bigl(\gamma_j\gamma_k + \bar\gamma_j\bar\gamma_k + i\gamma_j\bar\gamma_k - i\bar\gamma_j\gamma_k\bigr) \nonumber\\
  &= \frac{1}{4}\bigl(i E_{jk} - i E_{jk} V_j V_k - i E_{jk} V_k + i E_{jk} V_j\bigr) \nonumber\\
  &= \frac{i}{4}\, E_{jk}(1+V_j)(1-V_k).
  \label{eq:cdagc_VE}
\end{align}\par

\subsection{Qubit layout and edge mapping}

We place one occupation qubit on every vertex $(u,v)$ of the mode grid and one ancillary face qubit $f$ on every \emph{even} plaquette whose bottom-left corner $(u_0,v_0)$ satisfies $u_0+v_0 \equiv 0 \pmod 2$.

The remaining \emph{odd} plaquettes, with $u_1+v_1 \equiv 1 \pmod 2$, contain no face qubit and instead host the eight-qubit stabilizers $S$.

Every edge of the mode grid borders exactly one even (face-qubit) plaquette and one odd (empty) plaquette.\par

We adopt the canonical Pauli raising and lowering operators
\begin{equation}
  \sigma^\pm_j = \frac{1}{2}(X_j \pm i Y_j), \qquad
  Z_j = |0\rangle\langle 0| - |1\rangle\langle 1|,
  \label{eq:canonical_sigma}
\end{equation}
together with the occupation convention in which $c_j^\dagger \sim \sigma^+_j$ and $c_j \sim \sigma^-_j$ ($|0\rangle$ occupied, $|1\rangle$ empty), so that
\begin{equation}
  n_j = c_j^\dagger c_j \;\mapsto\; \sigma^+_j\sigma^-_j = \frac{1+Z_j}{2},
  \qquad
  V_j = 1 - 2n_j \;\mapsto\; -Z_j.
  \label{eq:V_map}
\end{equation}

Around each even plaquette $f=(u_0,v_0)$ with corners $BL=(u_0,v_0)$, $BR=(u_0+1,v_0)$, $TR=(u_0+1,v_0+1)$, and $TL=(u_0,v_0+1)$, we assign $X$ to the bottom corners ($BL, BR$) and $Y$ to the top corners ($TL, TR$), with $Y_f$ on horizontal edges and $X_f$ on vertical edges.

Explicitly, the four counterclockwise edge operators bordering face $f$ are
\begin{align}
  E_{BL\to BR} &\mapsto s_b\, X_{BL} X_{BR} Y_f, &
  E_{BR\to TR} &\mapsto s_r\, X_{BR} Y_{TR} X_f, \nonumber\\
  E_{TR\to TL} &\mapsto s_t\, Y_{TR} Y_{TL} Y_f, &
  E_{TL\to BL} &\mapsto s_l\, Y_{TL} X_{BL} X_f,
  \label{eq:edge_map}
\end{align}
where $s_b, s_r, s_t, s_l \in \{+1,-1\}$ are sign choices to be fixed by the loop identity.\par

We verify immediately that all required commutation and anticommutation relations hold:
\begin{itemize}
  \item Every edge operator contains $X$ or $Y$ on its two endpoints, hence anticommutes with $V_j = -Z_j$ at those endpoints and commutes with all other $V_m$.

  \item Two edges meeting at a corner of an \emph{even} plaquette $f$ carry the \emph{same} Pauli on their shared vertex ($X$ and $X$, or $Y$ and $Y$) and \emph{anticommuting} Paulis ($X_f$ and $Y_f$) on face qubit $f$; hence they anticommute.

  \item Two edges meeting at a corner of an \emph{odd} plaquette border \emph{different} face qubits (which commute) and carry \emph{opposite} Paulis ($X$ and $Y$) on their shared vertex, because each corner of an odd plaquette is simultaneously a bottom corner ($X$) of one neighboring even plaquette and a top corner ($Y$) of another; hence they also anticommute.

  \item Disjoint edges act on distinct vertices and, if they touch the same face qubit $f$, are parallel and therefore carry the same face Pauli ($X_f$ and $X_f$, or $Y_f$ and $Y_f$); hence all disjoint edges commute.
\end{itemize}\par

\subsection{Plaquette loop constraint}

Applying the loop identity~\eqref{eq:loop_id} to an even (face-qubit) plaquette $f$ using Eq.~\eqref{eq:edge_map} gives
\begin{align}
  E_{BL\to BR} E_{BR\to TR} E_{TR\to TL} E_{TL\to BL}
  &\mapsto (s_b s_r s_t s_l)\,(X_{BL}^2 X_{BR}^2 Y_{TR}^2 Y_{TL}^2)\,(Y_f X_f Y_f X_f) \nonumber\\
  &= (s_b s_r s_t s_l)\,(-i Z_f)^2 \nonumber\\
  &= -(s_b s_r s_t s_l)\, I.
  \label{eq:face_loop}
\end{align}

Because $Y_f X_f Y_f X_f = -I$, enforcing the fermionic loop identity~\eqref{eq:loop_id} identically on every face-qubit plaquette requires the exact sign constraint
\begin{equation}
  s_b s_r s_t s_l = -1.
  \label{eq:sign_constraint}
\end{equation}

With Eq.~\eqref{eq:sign_constraint} satisfied, no stabilizer is needed on the even plaquettes.\par

\subsection{Hopping operators}

From Eq.~\eqref{eq:cdagc_VE} with $V_j = -Z_j$, note the two elementary identities for any pair of vertices $(j,k)$:
\begin{align}
  \frac{i}{4}(X_j Y_k)(1-Z_j)(1+Z_k) &= -\sigma^+_j \sigma^-_k, \nonumber\\
  \frac{i}{4}(Y_j X_k)(1-Z_j)(1+Z_k) &= +\sigma^+_j \sigma^-_k,
  \label{eq:XY_to_sigma}
\end{align}
while reversing the direction ($E_{kj}=-E_{jk}$) gives the Hermitian conjugate with the \emph{exact same} overall sign.\par

\paragraph{Vertical hopping (weight 3).}
For a vertical bond directed upward from $b=(u,v)$ to $t=(u,v+1)$:
\begin{itemize}
  \item If $u+v$ is \emph{even}, the bond is the left edge of face $f=(u,v)$, so $E_{b\to t} = -E_{TL\to BL} = -s_l\, X_b Y_t X_f$.

  By Eq.~\eqref{eq:XY_to_sigma},
  \begin{equation}
    c_b^\dagger c_t \mapsto (+s_l)\,\sigma^+_b \sigma^-_t X_f, \qquad
    c_t^\dagger c_b \mapsto (+s_l)\,\sigma^+_t \sigma^-_b X_f.
    \label{eq:vert_even}
  \end{equation}

  \item If $u+v$ is \emph{odd}, the bond is the right edge of face $f=(u-1,v)$, so $E_{b\to t} = E_{BR\to TR} = +s_r\, X_b Y_t X_f$.

  By Eq.~\eqref{eq:XY_to_sigma},
  \begin{equation}
    c_b^\dagger c_t \mapsto (-s_r)\,\sigma^+_b \sigma^-_t X_f, \qquad
    c_t^\dagger c_b \mapsto (-s_r)\,\sigma^+_t \sigma^-_b X_f.
    \label{eq:vert_odd}
  \end{equation}
\end{itemize}\par

\paragraph{Horizontal hopping (weight 5).}
A horizontal Hubbard bond of fixed spin connects $u=(u,v)$ to $w=(u+2,v)$ across the intervening opposite-spin mode $m=(u+1,v)$.

By the composite edge identity~\eqref{eq:composite_edge}, $E_{u\to w} = i\,E_{u\to m} E_{m\to w}$:
\begin{itemize}
  \item If $u+v$ is \emph{even}, $(u,m)$ is the bottom edge of face $f_1=(u,v)$ ($E_{u\to m}=+s_b X_u X_m Y_{f_1}$) and $(m,w)$ is the reversed top edge of face $f_2=(u+1,v-1)$ ($E_{m\to w}=-s_t Y_m Y_w Y_{f_2}$).

  Since $X_m Y_m = i Z_m$,
  \begin{equation}
    E_{u\to w} = i\,(+s_b X_u X_m Y_{f_1})(-s_t Y_m Y_w Y_{f_2})
               = (+s_b s_t)\, X_u Z_m Y_w Y_{f_1} Y_{f_2}.
    \label{eq:E_hor_even}
  \end{equation}

  Applying Eq.~\eqref{eq:XY_to_sigma} yields
  \begin{equation}
    c_u^\dagger c_w \mapsto (-s_b s_t)\,\sigma^+_u \sigma^-_w Z_m Y_{f_1} Y_{f_2}.
    \label{eq:hor_even}
  \end{equation}

  \item If $u+v$ is \emph{odd}, $(u,m)$ is the reversed top edge of face $f_1=(u,v-1)$ ($E_{u\to m}=-s_t Y_u Y_m Y_{f_1}$) and $(m,w)$ is the bottom edge of face $f_2=(u+1,v)$ ($E_{m\to w}=+s_b X_m X_w Y_{f_2}$).

  Since $Y_m X_m = -i Z_m$,
  \begin{equation}
    E_{u\to w} = i\,(-s_t Y_u Y_m Y_{f_1})(+s_b X_m X_w Y_{f_2})
               = (-s_b s_t)\, Y_u Z_m X_w Y_{f_1} Y_{f_2}.
    \label{eq:E_hor_odd}
  \end{equation}

  Applying the second line of Eq.~\eqref{eq:XY_to_sigma} gives the \emph{exact same} sign:
  \begin{equation}
    c_u^\dagger c_w \mapsto (-s_b s_t)\,\sigma^+_u \sigma^-_w Z_m Y_{f_1} Y_{f_2}.
    \label{eq:hor_odd}
  \end{equation}
\end{itemize}

In both parities, the reversed hopping $c_w^\dagger c_u$ carries the identical sign $(-s_b s_t)$.\par

Combining Eqs.~\eqref{eq:sign_constraint}, \eqref{eq:vert_even}, \eqref{eq:vert_odd}, \eqref{eq:hor_even}, and \eqref{eq:hor_odd} yields a strict gauge-invariant relation among the hopping signs:
\begin{equation}
  \eta_{\rm vert}^{\rm even}\, \eta_{\rm vert}^{\rm odd}\, \eta_{\rm hor}
  = (+s_l)(-s_r)(-s_b s_t)
  = s_b s_r s_t s_l = -1.
  \label{eq:sign_invariant}
\end{equation}

Consequently, under the $n_j=(1+Z_j)/2$ convention it is algebraically impossible for all vertical and all horizontal hopping terms to carry $+1$ simultaneously.

Table~\ref{tab:gauges} summarizes the two cleanest gauge choices satisfying Eq.~\eqref{eq:sign_constraint}.

In the main text, we adopt \textbf{Gauge~1}, $(s_b,s_r,s_t,s_l)=(+1,-1,+1,+1)$, in which every vertical hopping bond has uniform sign $+1$ and every horizontal hopping bond has uniform sign $-1$, with no spatial sign alternation across the lattice:
\begin{equation}
  c^\dagger_{i\sigma} c_{j\sigma} \mapsto
  \begin{cases}
    +\,\sigma^+_{i\sigma}\sigma^-_{j\sigma} X_f & (\text{vertical}),\\[3pt]
    -\,\sigma^+_{i\sigma}\sigma^-_{j\sigma} Z_m Y_{f_1} Y_{f_2} & (\text{horizontal}).
  \end{cases}
  \label{eq:dk_gauge1}
\end{equation}\par

\begin{table}[t]
\centering
\caption{Representative gauge choices satisfying $s_b s_r s_t s_l = -1$ in the canonical $\sigma^\pm=(X\pm iY)/2$, $n_j=(1+Z_j)/2$ convention.

Both yield identical odd-plaquette stabilizers $S=+Z_{BL}Z_{BR}Z_{TR}Z_{TL}X_{f_L}X_{f_R}Y_{f_T}Y_{f_B}$ and zero spurious flux.}
\label{tab:gauges}
\begin{ruledtabular}
\begin{tabular}{cccccc}
  Gauge & $(s_b, s_r, s_t, s_l)$ & $\eta_{\rm vert}^{\rm even}$ & $\eta_{\rm vert}^{\rm odd}$ & $\eta_{\rm hor}$ (all) & Stabilizer $S$ \\
  \hline
  Gauge 1 (main text) & $(+1, -1, +1, +1)$ & $+1$ & $+1$ & $-1$ & $+1 \times ZZZZXXYY$ \\
  Gauge 2             & $(+1, +1, -1, +1)$ & $+1$ & $-1$ & $+1$ & $+1 \times ZZZZXXYY$ \\
\end{tabular}
\end{ruledtabular}
\end{table}

\subsection{Stabilizers and diagonal terms}

On each \emph{odd} (face-qubit-free) plaquette $(u_1,v_1)$ ($u_1+v_1 \equiv 1 \pmod 2$), the four surrounding edges border four distinct neighboring face qubits $f_B=(u_1,v_1-1)$, $f_R=(u_1+1,v_1)$, $f_T=(u_1,v_1+1)$, and $f_L=(u_1-1,v_1)$.

Using Eq.~\eqref{eq:edge_map}, the counterclockwise loop product around this odd plaquette is
\begin{align}
  S &= E_{BL\to BR} E_{BR\to TR} E_{TR\to TL} E_{TL\to BL} \nonumber\\
    &\mapsto (-s_t Y_{BL}Y_{BR}Y_{f_B})(-s_l X_{BR}Y_{TR}X_{f_R})(-s_b X_{TR}X_{TL}Y_{f_T})(-s_r Y_{TL}X_{BL}X_{f_L}) \nonumber\\
    &= (s_b s_r s_t s_l)\,(-i Z_{BL})(-i Z_{BR})(-i Z_{TR})(+i Z_{TL})\, X_{f_L} X_{f_R} Y_{f_T} Y_{f_B} \nonumber\\
    &= -(s_b s_r s_t s_l)\, Z_{BL} Z_{BR} Z_{TR} Z_{TL} X_{f_L} X_{f_R} Y_{f_T} Y_{f_B} \nonumber\\
    &= +\,Z_{BL} Z_{BR} Z_{TR} Z_{TL} X_{f_L} X_{f_R} Y_{f_T} Y_{f_B},
  \label{eq:stabilizer_deriv}
\end{align}
where we used $s_b s_r s_t s_l=-1$ in the final line.

Thus, for every valid gauge, the loop identity~\eqref{eq:loop_id} on an odd plaquette reduces to the eight-qubit stabilizer condition $S = +1$ illustrated by the shaded diamond in Fig.~1(b) of the main text.

Within the common $+1$ eigenspace of all such stabilizers, the encoded Pauli algebra is strictly isomorphic to the even fermionic algebra on the square lattice~\cite{Derby2021}.\par

As an explicit consistency check on a physical $1\times 1$ Hubbard plaquette for a single spin species---say spin-up vertices $(0,0)\to(2,0)\to(2,1)\to(0,1)\to(0,0)$ enclosing one even face $f_A=(0,0)$ and one odd plaquette $(1,0)$---multiplying the four Hubbard edge operators under Gauge~1 gives
\begin{align}
  E_{(0,0)\to(2,0)} E_{(2,0)\to(2,1)} E_{(2,1)\to(0,1)} E_{(0,1)\to(0,0)}
  &= (+X_{0,0}Z_{1,0}Y_{2,0}Y_{f_A}Y_{f_B})(-X_{2,0}Y_{2,1}X_{f_R}) \nonumber\\
  &\quad\times (+Y_{0,1}Z_{1,1}X_{2,1}Y_{f_A}Y_{f_T})(+X_{0,0}Y_{0,1}X_{f_A}) \nonumber\\
  &= +\,Z_{1,0}Z_{2,0}Z_{2,1}Z_{1,1} X_{f_A} X_{f_R} Y_{f_B} Y_{f_T} = +S,
  \label{eq:zero_flux}
\end{align}
which equals $+1$ in the physical $S=+1$ subspace, confirming zero spurious magnetic flux.\par

Finally, under $n_{i\sigma}=\tfrac{1}{2}(1+Z_{i\sigma})$, the diagonal interaction and pinning terms become
\begin{align}
  U\sum_i n_{i\uparrow}n_{i\downarrow} &\mapsto \frac{U}{4}\sum_i \bigl(1 + Z_{i\uparrow} + Z_{i\downarrow} + Z_{i\uparrow}Z_{i\downarrow}\bigr), \nonumber\\
  \mu(\tau)\sum_{i\in\mathcal P}(n_{i\uparrow}+n_{i\downarrow}) &\mapsto \frac{\mu(\tau)}{2}\sum_{i\in\mathcal P}\bigl(Z_{i\uparrow} + Z_{i\downarrow}\bigr) + \text{const.},
  \label{eq:diag_terms}
\end{align}
showing directly that the time-dependent pinning potential merges with the single-qubit $Z$ rotations of the on-site interaction and introduces no additional entangling gates.

Note also that conjugating every occupation qubit by the global unitary $\mathcal U = \prod_j X_j$ maps $Z_j \to -Z_j$ and $\sigma^+_j \leftrightarrow \sigma^-_j$, transforming Gauge~1 into the alternative occupation convention $n_{i\sigma}=\tfrac{1}{2}(1-Z_{i\sigma})$ with $c^\dagger_{i\sigma}c_{j\sigma}\mapsto +\sigma^-_{i\sigma}\sigma^+_{j\sigma}X_f$ (vertical) and $+\sigma^-_{i\sigma}\sigma^+_{j\sigma}Z_m Y_{f_1}Y_{f_2}$ (horizontal), while leaving $S=+1$ and $Z_{i\uparrow}Z_{i\downarrow}=(1-2n_{i\uparrow})(1-2n_{i\downarrow})$ invariant.\par

\section{One-Dimensional Ring Simulations}
\label{sec:1d_details}

Here we provide the complete simulation parameters, correlation-length fitting protocol and window-sensitivity check, and spin--charge separation probe analysis for the 196-site doped Hubbard ring shown in Fig.~2 of the main text.\par

\subsection{Ring setup and energy benchmarks}

We simulate a closed ring of $L = N_s = 196$ sites with $N_\uparrow = N_\downarrow = 84$ fermions ($N_e = 168$, hole doping $\delta = 28/196 = 1/7$) at $U = 4t$ in the global $\mathrm{SU}(2)$ spin-singlet sector ($S = 0$, $S_z^{\mathrm{tot}} = 0$).

One pinning site is placed on every seventh site ($|\mathcal{P}| = 28$), partitioning the ring into $28$ six-site half-filled Mott segments so that every pinned site experiences an identical local environment.

We impose a spin-independent $\pi$ boundary twist (antiperiodic boundary condition $c_{j+L,\sigma} = -c_{j,\sigma}$, reversing the hopping sign on the closing bond) to lift ground-state degeneracy and select a unique spin-singlet ground state.\par

The uniform-ring reference state $|\psi_{\rm ref}\rangle$ (energy $E_{\rm ref} = \langle\psi_{\rm ref}|H_{\rm FH}|\psi_{\rm ref}\rangle$) is obtained via 24 sweeps of $\mathrm{SU}(2)$-symmetric DMRG~\cite{White1992,Schollwock2011} at $\mu = 0$ with the same filling and boundary twist.

Starting from the $\mathrm{SU}(2)$-symmetric DMRG singlet ground state of $H(10t)$, each linear ramp $\mu(\tau) = 10t(1-\tau/T)$ is evolved via two-site TDVP~\cite{Schollwock2011,Haegeman2016}, retaining up to $800$ $\mathrm{SU}(2)$ multiplets with singular-value truncation cutoff $10^{-8}$.

The linear ramp is discretized with time step $\Delta\tau = 0.1\hbar/t$, evaluating $\mu(\tau)$ at the beginning of each step; $T = 0$ denotes sudden removal of the pinning potential without evolution.

Relative to $|\psi_{\rm ref}\rangle$, sudden release gives $\epsilon(0) = 0.241t$; the first sampled ramp dropping below $0.01t$ is $T = 30\hbar/t$ with $\epsilon(30\hbar/t) = 0.00708t$; and by $T = 100\hbar/t$ the excitation energy density reaches $\epsilon(100\hbar/t) = 0.00356t$, while the overlap amplitude reaches $|\langle\psi_{\rm ref}|\psi(100\hbar/t)\rangle| = 0.175$ (global fidelity $0.031$).\par

\subsection{Spin-correlation fitting}

We evaluate the translation-averaged equal-time spin correlation at distance $r = ma$,
\begin{equation}
  C_T(m) = \frac{1}{L}\sum_{j=1}^{L}\langle \mathbf{S}_j \cdot \mathbf{S}_{j+m}\rangle_T,
  \label{eq:ring_corr}
\end{equation}
with site indices taken modulo $L$.

Because every state lies in the $S = 0$ singlet sector, $\langle \mathbf{S}_j\rangle_T = 0$ identically, so $C_T(m)$ coincides with the connected spin correlation.

To visualize the spatial decay through the incommensurate $2k_F$ oscillations ($2k_F a = \pi(1-\delta) = 6\pi/7$, wavelength $7/3$ lattice spacings) in Fig.~2(b) of the main text, we extract the peak envelope of $|C_T(m)|$ by locating its local maxima versus $m$ and fitting the logarithms of successive peak heights linearly in $m$, continuing the envelope through measured later peaks wherever available.

At separation $r = 40a$, this envelope increases by over two orders of magnitude from $5.9\times 10^{-7}$ at $T = 30\hbar/t$ to $7.1\times 10^{-5}$ at $T = 100\hbar/t$, approaching the DMRG ground-state value of $9.4\times 10^{-4}$.\par

To extract the correlation length $\xi_T$ in Fig.~2(c) of the main text without discarding sign information, we fit the signed correlator $C_T(m)$ directly over the distance window $10 \le m \le 80$ to the asymptotic 1D repulsive-Hubbard Luttinger-liquid form~\cite{Schulz1990,Essler2010} multiplied by a common exponential cutoff [Eq.~(4) of the main text],
\begin{equation}
  C_T(m) \simeq e^{-ma/\xi_T}
  \left[\frac{B_T}{m^2} + A_T\frac{\cos(2k_F m a)\sqrt{\ln m}}{m^{1+K_\rho}}\right],
  \label{eq:sm_ringcutoff}
\end{equation}
where $2k_F a = 6\pi/7$ is fixed by the filling and the $\sqrt{\ln m}$ factor accounts for the marginally irrelevant $\mathrm{SU}(2)$ backscattering term.

We first fit the uniform-ring DMRG reference $C_{\rm ref}(m)$ over $10 \le m \le 80$ with the cutoff rate set to zero ($1/\xi_{\rm ref} = 0$), obtaining the Luttinger parameter $K_\rho = 0.797$.

Holding $K_\rho = 0.797$ fixed, we then fit $(A_T, B_T, \xi_T)$ independently for each adiabatically prepared state $|\psi(T)\rangle$, so that $\xi_T$ measures the spatial range over which $C_T(m)$ follows the ground-state algebraic decay before nonadiabatic damping takes over.\par

Over the eight sampled ramp times $Tt/\hbar = 30, 40, \ldots, 100$, $\xi_T$ grows smoothly from $11.57a$ to $18.81a$ and is well captured by an equal-weight linear regression,
\begin{equation}
  \frac{\xi_T}{a} = 8.6544 + 0.10106\,\frac{Tt}{\hbar} \qquad (R^2 = 0.998).
  \label{eq:ring_xi_fit}
\end{equation}

To test sensitivity to short-distance corrections in the spatial fit window, shifting the lower cutoff from $m_{\min} = 10$ to $m_{\min} = 12$ while keeping $m_{\max} = 80$ preserves the linear scaling with $T$ and increases the fitted slope from $0.101$ to $0.125$.

Note that Eq.~\eqref{eq:ring_xi_fit} compares endpoints of separate finite-time ramps across $30 \le Tt/\hbar \le 100$ rather than tracking a single-quench light cone.\par

\subsection{Spin--charge separation probe}

To probe spin--charge separation~\cite{Vijayan2020} [Fig.~2(d) of the main text], we apply a weak spin-selective Gaussian phase imprint to each prepared endpoint $|\psi(T)\rangle$ (and identically to $|\psi_{\rm ref}\rangle$),
\begin{equation}
  U_{\rm pulse} = \exp\!\left(-i\sum_{j=1}^{L} \theta_j n_{j\uparrow}\right),
  \qquad
  \theta_j = \theta_0 \exp\!\left(-\frac{d_j^2}{2\sigma^2}\right),
  \label{eq:phase_pulse}
\end{equation}
with amplitude $\theta_0 = 0.1$, center $j_0 = 101.5$, width $\sigma = 4$ sites, and $d_j = \min(|j-j_0|, L - |j-j_0|)$ the shortest ring distance to $j_0$.

Because $U_{\rm pulse}$ commutes with all local occupation operators $n_{j\sigma}$, it leaves both the charge density $\langle n_j\rangle$ and spin density $\langle S_j^z\rangle$ strictly unperturbed at probe time $\tau = 0$, while imparting a localized spin-$\uparrow$ momentum kick ($\propto -\partial_j\theta_j$) that excites counterpropagating charge ($n_j = n_{j\uparrow}+n_{j\downarrow}$) and spin ($S_j^z = \tfrac{1}{2}(n_{j\uparrow}-n_{j\downarrow})$) currents simultaneously.\par

Both the pulsed state $|\psi_{\rm pulse}(\tau)\rangle = e^{-i H_{\rm FH}\tau/\hbar} U_{\rm pulse}|\psi(T)\rangle$ and an unpulsed copy $|\psi_{\rm unpulsed}(\tau)\rangle = e^{-i H_{\rm FH}\tau/\hbar}|\psi(T)\rangle$ are evolved under the uniform ring Hamiltonian $H_{\rm FH}$ for $0 \le \tau \le 5\hbar/t$.

Forming the equal-time differences
\begin{align}
  \delta\langle n_j(\tau)\rangle &= \langle n_j(\tau)\rangle_{\rm pulse} - \langle n_j(\tau)\rangle_{\rm unpulsed}, \nonumber\\
  \delta\langle S_j^z(\tau)\rangle &= \langle S_j^z(\tau)\rangle_{\rm pulse} - \langle S_j^z(\tau)\rangle_{\rm unpulsed}
  \label{eq:probe_diff}
\end{align}
removes any residual post-ramp background evolution of $|\psi(T)\rangle$.

The resulting density responses $\delta\langle n_j(\tau)\rangle$ and $\delta\langle S_j^z(\tau)\rangle$ are fitted to counterpropagating waveforms to extract the effective charge and spin velocities $v_c$ and $v_s$.

To quantify systematic sensitivity to filtering and fit range, each extraction is repeated across a grid of $3\times 5 = 15$ analysis settings (three spatial smoothing widths combined with five probe-time windows within $0 \le \tau \le 5\hbar/t$).

The markers and error bars in Fig.~2(d) of the main text (and the dashed lines and shaded bands for $|\psi_{\rm ref}\rangle$) represent the mean and one standard deviation over these 15 fits.

At $T = 100\hbar/t$, the prepared state yields $v_c = 1.890(9)\,at/\hbar$ and $v_s = 1.255(6)\,at/\hbar$, agreeing within uncertainty with the DMRG ground-state reference values $v_c^{\rm ref} = 1.895(9)\,at/\hbar$ and $v_s^{\rm ref} = 1.257(7)\,at/\hbar$.\par

\section{Four-Leg Ladder Simulations}
\label{sec:2d_details}

This section documents the numerical parameters, energy-scaling fits, charge-stripe profiles, and connected spin-correlation-length fits for the open $L_x\times 4$ ladders ($L_x = 8, 16, 24, 32$) presented in Fig.~3 and the End Matter (Fig.~4) of the main text.\par

\subsection{DMRG and TDVP setup}

We simulate open $L_x \times 4$ Hubbard ladders at $U = 4t$, hole doping $\delta = 1/8$, and $S_z^{\mathrm{tot}} = 0$ ($N_\uparrow = N_\downarrow = 7 L_x / 4$).

Each $8\times 4$ unit cell hosts 28 fermions on average and a central $2\times 2$ pinning block on rungs $x \equiv 4, 5 \pmod 8$ and inner legs $y \in \{2, 3\}$ (1-indexed), repeated periodically every eight rungs so that $|\mathcal{P}| = L_x/2 = N_s/8$.\par

For each ladder length, the reference state $|\psi_{\rm ref}\rangle$ is computed via variational DMRG at bond dimension $D = 8000$ under a small residual pinning potential $\mu = 0.01t$ to fix the spatial phase of the period-8 stripes.

Its reference energy $E_{\rm ref} = \langle\psi_{\rm ref}|H_{\rm FH}|\psi_{\rm ref}\rangle$ is then evaluated directly under the uniform Hamiltonian $H_{\rm FH}$ ($\mu = 0$) without further zero-field optimization.

Of the four lengths, the $L_x = 8$ and $L_x = 32$ reference runs satisfied the prescribed DMRG energy stopping tolerance, whereas $L_x = 16$ and $24$ reached the maximum sweep budget at $D = 8000$.

For any variational reference energy $E_{\rm ref} \ge E_0$ above the exact ground-state energy $E_0$, the true excitation energy density relative to $E_0$ exceeds the reported $\epsilon(T)$ by $(E_{\rm ref} - E_0)/N_s \ge 0$.

Conversely, as shown in Fig.~4 (End Matter) of the main text, the TDVP energies decrease strictly monotonically with bond dimension over $D = 1100$--$1500$ ($D = 1200$--$1500$ on $8\times 4$), so the $D = 1500$ values serve as conservative upper bounds relative to $E_{\rm ref}$.\par

Each real-time adiabatic ramp starts from the DMRG ground state of $H(10t)$ at the target TDVP bond dimension and evolves under $\mu(\tau) = 10t(1-\tau/T)$ via one-site TDVP~\cite{Haegeman2016} with step size $\Delta\tau = 0.1\hbar/t$.

We sample seven finite ramp durations $u = Tt/\hbar \in \{5, 10, 15, 20, 25, 35, 50\}$ together with sudden release ($T = 0$), using $D = 1500$ for the excitation-energy fits and staggered spin maps in Fig.~3(a--c) and multiple bond dimensions ($D \in \{1100, 1200, 1300, 1400, 1500\}$ for $L_x=16,24,32$ and $D \in \{1200, 1300, 1400, 1500\}$ for $L_x=8$) for the correlation-length and convergence studies in Fig.~3(d) and Fig.~4 of the End Matter.\par

\subsection{Excitation energy scaling}

For each ladder length at $D = 1500$, we fit all seven finite ramp endpoints $u = Tt/\hbar \in \{5, 10, 15, 20, 25, 35, 50\}$ to the three-parameter power law
\begin{equation}
  \frac{\epsilon(T)}{t} = c + A\left(\frac{10}{u}\right)^\beta,
  \label{eq:ladder_efit}
\end{equation}
yielding decay exponents $\beta \in [0.99, 1.09]$ across the four system sizes.

Between $T = 5\hbar/t$ and $T = 50\hbar/t$, $\epsilon(T)$ drops from $0.055t$--$0.058t$ down to the values listed in Table~\ref{tab:ladder_summary}.

Inverting Eq.~\eqref{eq:ladder_efit} gives the ramp time $T_\epsilon$ required to reach fixed target excitation energy densities [Fig.~3(b) of the main text].

Quadrupling the ladder length from $L_x = 8$ to $32$ increases $T_{0.030}$ by a factor of $1.18$ ($9.9$ to $11.7\hbar/t$) and $T_{0.015}$ by a factor of $1.65$ ($27.2$ to $44.8\hbar/t$).

Note that on $32\times 4$, the lowest directly simulated value $\epsilon(50\hbar/t) = 0.015027t$ lies just above $0.015t$, so $T_{0.015} = 44.8\hbar/t$ is inferred solely from the seven-point fitted curve~\eqref{eq:ladder_efit}.\par

\begin{table}[t]
\centering
\caption{Excitation energy density benchmarks ($D=1500$ TDVP relative to $D=8000$ DMRG references), fitted threshold times $T_\epsilon$, and inner-leg connected spin correlation lengths $\xi_T/a_x$ for open $L_x\times 4$ ladders ($U=4t$, $\delta=1/8$).}
\label{tab:ladder_summary}
\begin{ruledtabular}
\begin{tabular}{cccccccc}
  $L_x\times 4$ & $\epsilon(50\hbar/t)/t$ & $T_{0.030}\,[\hbar/t]$ & $T_{0.015}\,[\hbar/t]$ & $\xi_0/a_x$ ($D=1500$) & $\xi_{15}/a_x$ ($D=1500$) & $\xi_{50}/a_x$ ($D=1500$) & $\xi_{\rm ref}/a_x$ (DMRG) \\
  \hline
  $8\times 4$  & $0.01212$ & $9.9$  & $27.2$ & \textemdash & \textemdash & \textemdash & \textemdash \\
  $16\times 4$ & $0.01318$ & $11.2$ & $34.6$ & [Fig.~3(d)] & [Fig.~3(d)] & [Fig.~3(d)] & [Fig.~3(d)] \\
  $24\times 4$ & $0.01445$ & $11.7$ & $41.6$ & $5.95$ & $1.84$ & $2.75$ & $4.80$ \\
  $32\times 4$ & $0.01503$ & $11.7$ & $44.8^\dagger$ & $5.45$ & $1.99$ & $2.46$ & $4.23$ \\
\end{tabular}
\end{ruledtabular}
\vspace{2pt}
\raggedright\footnotesize $^\dagger$For $32\times 4$, the lowest simulated value is $\epsilon(50\hbar/t)=0.015027t$, so $T_{0.015}=44.8\hbar/t$ is inferred from the fit curve Eq.~\eqref{eq:ladder_efit}.
\end{table}

\subsection{Charge and spin stripe profiles}

To locate the hole stripes independently of the spin maps, we measure the rung-averaged net hole density
\begin{equation}
  \bar{h}(x) = 1 - \frac{1}{4}\sum_{y=1}^{4}\langle n_{x,y}\rangle.
  \label{eq:rung_hole}
\end{equation}

On the $24\times 4$ ladder, $\bar{h}(x)$ displays three period-8 hole-density maxima near rungs $x = 4$, $12$--$13$, and $21$ in both the $D = 8000$ DMRG reference and the $T = 50\hbar/t$, $D = 1500$ adiabatically prepared state.

At $T = 50\hbar/t$, the prepared state yields $\bar{h}(12) = 0.196$ at the central stripe peak and $\bar{h}(16) = 0.059$ in the adjacent magnetic domain trough, compared with $0.152$ and $0.102$ in the DMRG reference---indicating that the finite-time state retains slightly stronger charge modulation while already delocalizing the majority of the initially pinned holes.\par

Because the initial pinning pattern and open boundaries couple strictly to spin-independent charge density and can favor the period-8 charge wavelength, the rung-averaged staggered spin correlation $C_s(j,k)$ [Eq.~(5) of the main text, with $|j-k|<2$ masked in Fig.~3(c)] provides an independent dynamical test of antiphase stripe order~\cite{White2003,Zheng2017}.

On $24\times 4$ at $T = 50\hbar/t$ ($D = 1500$), we find:
\begin{itemize}
  \item Within a magnetic domain: $C_s(7,10) = +0.041$ (TDVP) versus $+0.025$ (DMRG);

  \item Across the central hole stripe: $C_s(8,16) = -0.0084$ (TDVP) versus $-0.023$ (DMRG), confirming dynamical $\pi$-phase inversion;

  \item Across two hole stripes: $C_s(8,23) = +5.4\times 10^{-4}$ (TDVP), recovering the positive staggered phase and completing the period-16 spin modulation.
\end{itemize}

On $32\times 4$ at the same ramp time and bond dimension ($T = 50\hbar/t$, $D = 1500$), by contrast, $C_s(8,16) = +0.015$ has not yet inverted sign relative to the DMRG reference value $-0.024$.\par

\subsection{Spin correlation length fits}

To separate the spatial range of spin correlations from both the antiphase sign reversals and intra-cell charge-stripe oscillations, we evaluate the connected spin correlation appropriate to fixed-$S_z^{\mathrm{tot}}$ MPS states,
\begin{equation}
  G_{ij} = \langle \mathbf{S}_i \cdot \mathbf{S}_j\rangle - \langle S_i^z\rangle\langle S_j^z\rangle.
  \label{eq:conn_spin}
\end{equation}

We restrict to pairs of sites $(a,y)$ and $(b,y)$ lying on the same inner leg ($y \in \{2, 3\}$) whose rung coordinates both satisfy
\begin{equation}
  a \equiv 0 \text{ or } 1 \pmod 8, \qquad
  b \equiv 0 \text{ or } 1 \pmod 8, \qquad
  r = |a-b|\,a_x \ge 2 a_x,
  \label{eq:mod8_pairs}
\end{equation}
where $a_x$ denotes the rung spacing.

These rungs lie at equivalent magnetic-domain positions relative to the period-8 hole stripes (centered at rungs $4,5 \pmod 8$), producing:
\begin{itemize}
  \item $L_x = 16$: rungs $\{1, 8, 9, 16\}$ $\Rightarrow$ 3 distinct separations $r/a_x \in \{7, 8, 15\}$;

  \item $L_x = 24$: rungs $\{1, 8, 9, 16, 17, 24\}$ $\Rightarrow$ 6 distinct separations $r/a_x \in \{7, 8, 9, 15, 16, 23\}$;

  \item $L_x = 32$: rungs $\{1, 8, 9, 16, 17, 24, 25, 32\}$ $\Rightarrow$ 9 distinct separations $r/a_x \in \{7, 8, 9, 15, 16, 17, 23, 24, 31\}$.
\end{itemize}\par

For each distinct separation $r$, we average $|G_{ij}|$ over all selected pairs and both inner legs to obtain $\overline{|G|}_T(r)$, and perform an equal-weight linear regression of $\ln\overline{|G|}_T(r)$ against $r$,
\begin{equation}
  \ln \overline{|G|}_T(r) = \ln A - \frac{r}{\xi_T}.
  \label{eq:xi_fit}
\end{equation}

For each fixed ladder length $L_x$ and TDVP bond dimension $D$, all eight ramp durations ($T = 0$, $5$, $10$, $15$, $20$, $25$, $35$, and $50\,\hbar/t$) share a common intercept $\ln A$ while retaining independent decay lengths $\xi_T$; this shared-amplitude constraint eliminates covariance between $A$ and $\xi_T$ when comparing ramp durations.\par

As summarized in Table~\ref{tab:ladder_summary} and Fig.~3(d) of the main text, rapid hole release first reduces $\xi_T$ from its pinned Mott value ($\xi_0 = 5.95 a_x$ on $24\times 4$ and $5.45 a_x$ on $32\times 4$ at $D=1500$) to a minimum near $T = 15\hbar/t$ ($1.84 a_x$ and $1.99 a_x$).

At late times ($20 \le Tt/\hbar \le 50$), bond-dimension truncation governs recovery: on $24\times 4$, $\xi_T/a_x$ rises steadily from $2.08$ to $2.75$ at $D = 1500$ whereas it decays from $2.16$ to $1.63$ at $D = 1100$; on $32\times 4$ at $D = 1500$, it edges from $2.39$ to $2.46$ (changing by $<0.01 a_x$ between $T = 35$ and $50\hbar/t$), sitting right at the truncation crossover.

Both final lengths remain below the $D=8000$ DMRG references ($4.80 a_x$ and $4.23 a_x$).

Together with the consistent upward regrowth across all five bond dimensions $D = 1100$--$1500$ on $16\times 4$ [Fig.~3(d) of the main text], this behavior confirms that finite-$D$ entanglement truncation suppresses late-time spin correlation growth on the longest ladders.\par

\section{Fidelity Susceptibility}
\label{sec:chi_details}

Here we derive the perturbative spectral representation of the fidelity susceptibility $\chi_F(\mu)$, relate it to the centered finite-difference estimator and geodesic nonlinear ramps, and document the DMRG initialization branches and convergence checks behind Fig.~5 (End Matter) of the main text.\par

\subsection{Spectral representation and estimator}

Writing $H(\mu) = H_{\rm FH} + \mu \hat{N}_{\mathcal{P}}$ with $\hat{N}_{\mathcal{P}} \equiv \sum_{i\in\mathcal{P}} n_i$, the derivative of the Hamiltonian along the adiabatic path is $\partial_\mu H = \hat{N}_{\mathcal{P}}$.

Let $\{|\psi_n(\mu)\rangle, E_n(\mu)\}_{n\ge 0}$ denote the instantaneous eigenstates and eigenenergies of $H(\mu)$ within the fixed $(N_\uparrow, N_\downarrow)$ particle-number sector, assuming a nondegenerate ground state $|\psi_0(\mu)\rangle$.

Expanding $|\psi_0(\mu + \delta\mu)\rangle$ to second order in Rayleigh--Schr\"odinger perturbation theory (with parallel-transport phase gauge $\langle\psi_0(\mu)|\partial_\mu\psi_0(\mu)\rangle = 0$) gives
\begin{equation}
  |\psi_0(\mu+\delta\mu)\rangle
  = \left[1 - \frac{\delta\mu^2}{2}\sum_{n>0}\frac{|\langle\psi_n(\mu)|\hat{N}_{\mathcal{P}}|\psi_0(\mu)\rangle|^2}{\bigl(E_n(\mu)-E_0(\mu)\bigr)^2}\right]|\psi_0(\mu)\rangle
  + \delta\mu\sum_{n>0}\frac{\langle\psi_n(\mu)|\hat{N}_{\mathcal{P}}|\psi_0(\mu)\rangle}{E_0(\mu)-E_n(\mu)}|\psi_n(\mu)\rangle
  + \mathcal{O}(\delta\mu^3).
  \label{eq:rs_pert}
\end{equation}

Taking the overlap amplitude yields Eq.~(6) of the End Matter, $|\langle\psi_0(\mu)|\psi_0(\mu+\delta\mu)\rangle| = 1 - \tfrac{1}{2}\chi_F(\mu)\,\delta\mu^2 + \mathcal{O}(\delta\mu^4)$, where the fidelity susceptibility~\cite{You2007,Zanardi2007} takes the spectral form
\begin{equation}
  \chi_F(\mu) = \langle\partial_\mu\psi_0|\partial_\mu\psi_0\rangle - |\langle\psi_0|\partial_\mu\psi_0\rangle|^2
  = \sum_{n>0}\frac{|\langle\psi_n(\mu)|\hat{N}_{\mathcal{P}}|\psi_0(\mu)\rangle|^2}{\bigl[E_n(\mu)-E_0(\mu)\bigr]^2}
  \label{eq:chi_spectral}
\end{equation}
(measured in units of $t^{-2}$; in terms of the dimensionless parameter $\lambda = \mu/t$ with $\partial_\lambda H = t\hat{N}_{\mathcal{P}}$, $\chi_F(\lambda) = t^2\chi_F(\mu)$).\par

Equation~\eqref{eq:chi_spectral} clarifies two physical properties of the adiabatic doping path.

First, an excited state $|\psi_n(\mu)\rangle$ contributes only through its matrix element with $\hat{N}_{\mathcal{P}}$, which probes excitations that redistribute charge onto and off the pinned sites; purely spin-like low-lying states weakly coupled to $\hat{N}_{\mathcal{P}}$ are suppressed, whereas the peak near $\mu \approx 1.6$--$2.0t$ directly reflects collective charge delocalization and reorganization from the pinned Mott insulator into the stripe phase.

Second, in adiabatic perturbation theory~\cite{Albash2018}, the instantaneous Fubini--Study speed of ground-state rotation along $\mu(\tau)$ is $\sqrt{\chi_F(\mu)}\,|\dot{\mu}|$.

Setting $|\dot{\mu}| \propto 1/\sqrt{\chi_F(\mu)}$ defines the quantum-metric geodesic ramp~\cite{Rezakhani2009,Bukov2019}, which traverses the inert high-$\mu$ regime ($\mu \gtrsim 4t$, $\chi_F \approx 0$) rapidly and concentrates evolution time around the reorganization peak.\par

Numerically, we evaluate $\chi_F(\mu)$ from two separately optimized DMRG ground states at $\mu - h$ and $\mu + h$ with spacing $\Delta\mu = 2h = 0.02t$ ($h = 0.01t$) via the centered logarithmic estimator
\begin{equation}
  \chi_F(\mu) \simeq \frac{-2\ln\bigl|\langle\psi_0(\mu-h)|\psi_0(\mu+h)\rangle\bigr|}{(2h)^2}.
  \label{eq:chi_fd}
\end{equation}

Because $|\langle\psi_0(\mu-h)|\psi_0(\mu+h)\rangle| = 1 - \tfrac{1}{2}\chi_F(\mu)(2h)^2 + \mathcal{O}(h^4)$, centering eliminates $\mathcal{O}(h)$ discretization error and agrees with the linear overlap difference $2(1-F)/(2h)^2$ through $\mathcal{O}(h^2)$ while remaining strictly positive across the entire parameter scan.\par

\subsection{Peak scaling and convergence}

For Fig.~5 (End Matter) of the main text, DMRG ground states are generated sequentially along $\mu \in [0, 10t]$ ($U = 4t$, $\delta = 1/8$) to follow a continuous variational branch:
\begin{itemize}
  \item On $L_x = 8$, the DMRG branch is initialized from $\mu = 0$ and swept upward, using target bond dimension $D = 8000$ for $\mu < 2.5t$ and $D = 5000$ for the low-entanglement regime $\mu \ge 2.5t$.

  \item On $L_x = 16, 24, 32$, the DMRG branches are initialized from $\mu = 2.0t$ and swept both upward toward $\mu = 10t$ and downward toward $\mu \to 0$, using target bond dimension $D = 8000$ throughout.
\end{itemize}

Table~\ref{tab:chi_summary} summarizes the primary peaks $\chi_F^{\max}$ across all four ladders.

Along the common $\mu = 2.0t$ branch ($L_x = 16, 24, 32$), the peak occurs consistently at $\mu/t = 2.0$---roughly four-fifths of the way through the linear ramp---and grows nearly extensively with system size ($\chi_F^{\max}/N_s = 0.029, 0.034, 0.037\,t^{-2}$), exhibiting no rapid super-extensive blowup indicative of an exponentially closing gap across these lengths.

The slightly larger per-site peak on $8\times 4$ ($2.218\,t^{-2}$ at $\mu/t = 1.6$) reflects stronger open-boundary finite-size effects and its distinct $\mu = 0$ initialization branch.\par

\begin{table}[t]
\centering
\caption{Primary fidelity-susceptibility peaks $\chi_F^{\max}$ along the adiabatic doping path for open $L_x\times 4$ ladders ($U=4t$, $\delta=1/8$, $\Delta\mu=0.02t$).

Both DMRG endpoint states at every listed peak met the energy stopping criterion.}
\label{tab:chi_summary}
\begin{ruledtabular}
\begin{tabular}{cccccc}
  $L_x\times 4$ & $N_s$ & Branch origin & Peak $\mu/t$ & $\chi_F^{\max}\,[t^{-2}]$ & $\chi_F^{\max}/N_s\,[t^{-2}]$ \\
  \hline
  $8\times 4$  & $32$  & $\mu/t = 0$ & $1.6$ & $2.218$ & $0.069$ \\
  $16\times 4$ & $64$  & $\mu/t = 2$ & $2.0$ & $1.842$ & $0.029$ \\
  $24\times 4$ & $96$  & $\mu/t = 2$ & $2.0$ & $3.242$ & $0.034$ \\
  $32\times 4$ & $128$ & $\mu/t = 2$ & $2.0$ & $4.731$ & $0.037$ \\
\end{tabular}
\end{ruledtabular}
\end{table}

Crucially, both DMRG endpoint states $|\psi_0(\mu\pm h)\rangle$ at every marked primary peak (diamonds in Fig.~5 of the End Matter) met the prescribed energy convergence tolerance.

At several off-peak grid points on the longer ladders, one of the two endpoint MPS runs stopped at the sweep budget before reaching the strict tolerance.

In particular, as $\mu \to 0$, removal of the explicit pinning field restores near-degeneracy among competing stripe and magnetic-domain configurations, making finite-difference overlaps between independently optimized MPS states more sensitive to small variational differences and producing the modest low-$\mu$ uptick seen in Fig.~5 of the End Matter.

Finally, while the sampled grid exhibits smooth, nearly extensive peak growth up to $32\times 4$, a finite $\mu$ grid cannot rule out narrower avoided crossings between sampled points, and establishing an asymptotic 2D adiabatic scaling bound requires controlling excitation gaps and matrix elements as both length and width increase.\par

\section{Circuit Compilation and Resource Estimation}
\label{sec:gate_counts}

In this section, we document the full digital circuit architecture and exact logical resource budget for compiling a $T = 50\hbar/t$ adiabatic doping ramp ($500$ symmetric second-order Suzuki--Trotter steps, $\Delta\tau = 0.1\hbar/t$, $U = 4t$, $\delta = 1/8$) on an open $24\times 24$ Fermi--Hubbard lattice under the Derby--Klassen encoding layout of Sec.~\ref{sec:dk}.

We compare implementations on a fixed planar superconducting diamond grid~\cite{Google2023,Google2025} and a reconfigurable neutral-atom array~\cite{Evered2023,Evered2025,Bluvstein2026}, first deriving a conservative unoptimized Pauli-gadget baseline and then applying exact global-phase elimination, simultaneous hopping diagonalization, Hamming-weight phasing (HWP) with fused phase-gradient catalysis, Campbell $2\times 2$ plaquette-block decomposition, and certified single-qubit Clifford+$T$ synthesis to compress the fault-tolerant $T$-gate budget by up to two orders of magnitude (yielding the $7.4\times 10^6$ non-Clifford $T$-gate estimate reported in the main text).

Throughout this section, all gate counts refer to a single coherent realization of the adiabatic doping ramp from the prepared initial pinned state, excluding initial-state preparation, stabilizer encoding, magic-state distillation factories, and measurement sampling overhead.\par

\subsection{Qubit register and Trotter layers}

For an open $L_x \times L_y$ physical Hubbard lattice ($N_s = L_x L_y$), assigning adjacent spin-up and spin-down qubits to each site yields a $2L_x \times L_y$ spin-mode lattice ($u \in \{0,\ldots,2L_x-1\}$, $v \in \{0,\ldots,L_y-1\}$) with $N_{\rm occ} = 2 L_x L_y$ occupation qubits and $(2L_x - 1)(L_y - 1)$ elementary plaquettes.

Placing face qubits on alternating even plaquettes ($u_0 + v_0$ even) and, on a fixed superconducting grid, routing ancillas on the remaining odd plaquettes ($u_0 + v_0$ odd) gives
\begin{equation}
  N_{\rm face} = \left\lceil\frac{(2L_x-1)(L_y-1)}{2}\right\rceil,
  \qquad
  N_{\rm anc} = \left\lfloor\frac{(2L_x-1)(L_y-1)}{2}\right\rfloor.
  \label{eq:qubit_scaling}
\end{equation}

For $L_x = L_y = 24$ ($N_s = 576$), the $48\times 24$ mode grid contains $N_{\rm occ} = 1152$ occupation qubits and $47\times 23 = 1081$ plaquettes, split into $N_{\rm face} = 541$ face qubits and $N_{\rm anc} = 540$ odd plaquette centers.

Extrapolating the periodic $8\times 4$ cell pinning layout of the main text to $24\times 24$ places $18$ central $2\times 2$ pinning blocks at coordinates $x \bmod 8 \in \{3,4\}$ and $y \bmod 4 \in \{1,2\}$ (0-indexed), giving $|\mathcal{P}| = 72$ pinned sites and $N_e = 504$ fermions.

\begin{figure}[!tbp]
  \centering
  \includegraphics[width=\textwidth]{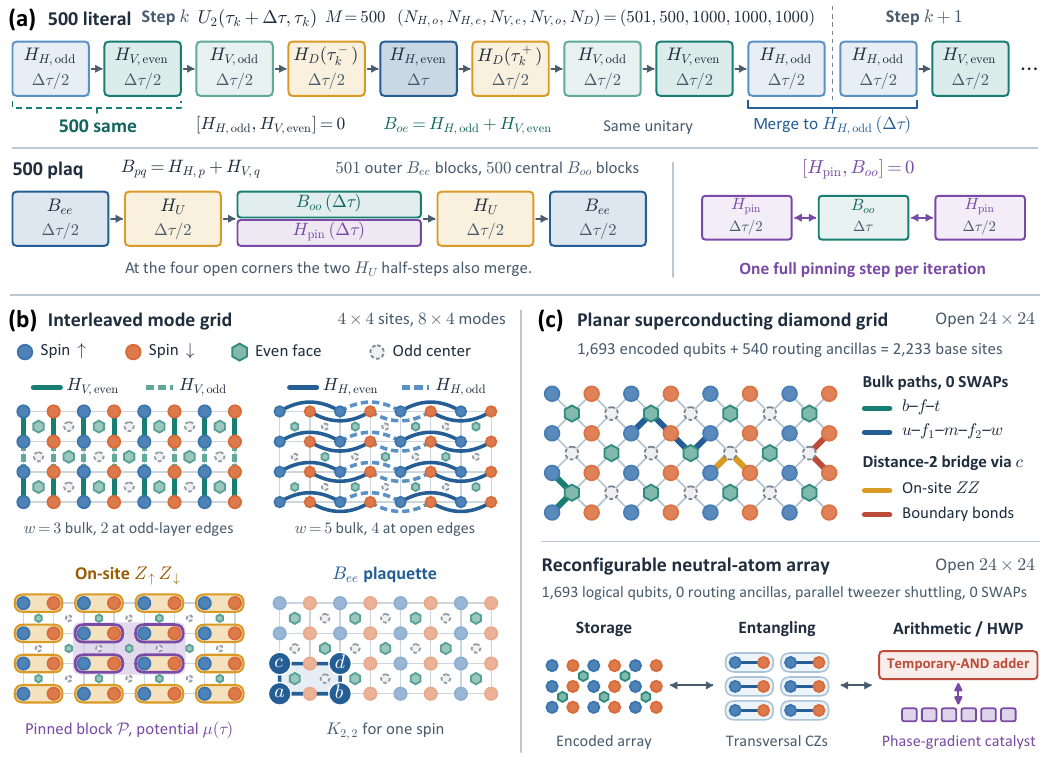}
  \caption{Macroscopic Trotter schedule, commuting-layer tiling, and hardware architecture for compiling the open $24\times 24$ doped Fermi--Hubbard ramp.

  (a) Symmetric second-order Suzuki--Trotter steps.

  The top timeline shows the baseline five-layer step $U_2(\tau_k+\Delta\tau,\tau_k)$ of Eq.~\eqref{eq:trotter_step} with exact merging of adjacent outer $H_{H,\mathrm{odd}}$ half-steps across $M=500$ steps (\texttt{500 literal}); because $[H_{H,\mathrm{odd}},H_{V,\mathrm{even}}]=0$ in the physical subspace, the outer pair merges directly into the plaquette block $B_{oe} = H_{H,\mathrm{odd}}+H_{V,\mathrm{even}}$ without altering the discrete unitary (\texttt{500 same}).

  The bottom timeline shows the plaquette-reordered second-order step (\texttt{500 plaq}), where $[H_{\mathrm{pin}}, B_{oo}]=0$ merges both pinning half-steps into a single full step per iteration.

  (b) Spatial tiling of the five commuting layers and a spin-matched $K_{2,2}$ hopping plaquette $B_{ee}$ on an illustrative $4\times 4$ physical ($8\times 4$ spin-mode) patch.

  (c) Hardware execution contrast between the fixed planar superconducting diamond grid ($1693$ encoded qubits plus $540$ routing ancillas, exploiting native zero-SWAP hopping paths and distance-2 bridges through center $c$) and the reconfigurable neutral-atom array ($1693$ logical qubits with zoned storage, transversal entangling, and arithmetic/HWP regions).}
  \label{fig:sm_arch}
\end{figure}

The base qubit register therefore comprises $N_{\rm enc} = 1152 + 541 = 1693$ encoded logical qubits on a reconfigurable neutral-atom array (requiring no routing ancillas thanks to parallel optical-tweezer shuttling) and $1693 + 540 = 2233$ logical positions on a planar superconducting diamond grid in which each plaquette center couples diagonally to its four corner occupation qubits [Fig.~1(b) of the main text and Fig.~\ref{fig:sm_arch}(c)].

Additional clean arithmetic ancillas used during HWP and phase catalysis are accounted for separately in Sec.~\ref{sec:tgate_compression}.\par

On the open mode lattice, boundary edges that would border a non-existent exterior even plaquette omit the corresponding face Pauli while preserving all fermionic anticommutation relations of Sec.~\ref{sec:dk}.

Explicit enumeration over all $540$ odd plaquettes yields $472$ interior weight-8 stabilizers and $68$ boundary weight-7 stabilizers (with no weight-6 stabilizers).

Because these $540$ odd-plaquette stabilizers are independent, their common $+1$ eigenspace has dimension $2^{1693-540} = 2^{1153}$, containing one extra two-level gauge degree of freedom relative to the $2^{1152}$-dimensional fermionic Fock space (which is fixed during initialization and commutes with all encoded Hamiltonian terms; we retain all $1693$ encoded qubits throughout without discarding a face qubit).\par

We partition the encoded Hamiltonian $H(\tau)$ into five internally commuting layers [Fig.~\ref{fig:sm_arch}(b)], consisting of four hopping matchings and one merged diagonal layer.
\begin{enumerate}
  \item \textbf{Horizontal odd hopping $H_{H,\mathrm{odd}}$} (physical columns $x \in \{1,3,\ldots,21\}$, $22$ spin-columns, $528$ spin-bonds total). The $22$ interior rows ($1 \le v \le 22$) yield $484$ \emph{weight-5} bonds ($X_u Z_m X_w Y_{f_1} Y_{f_2} + Y_u Z_m Y_w Y_{f_1} Y_{f_2}$), while the two boundary rows ($v = 0, 23$) lack one exterior face qubit and yield $44$ \emph{weight-4} bonds ($X_u Z_m X_w Y_f + Y_u Z_m Y_w Y_f$).

  \item \textbf{Horizontal even hopping $H_{H,\mathrm{even}}$} (physical columns $x \in \{0,2,\ldots,22\}$, $24$ spin-columns, $576$ spin-bonds total). This layer contains $528$ interior \emph{weight-5} bonds and $48$ boundary \emph{weight-4} bonds.

  \item \textbf{Vertical even hopping $H_{V,\mathrm{even}}$} (vertical rows $v \in \{0,2,\ldots,22\}$, $576$ spin-bonds total). Every bond borders an interior even plaquette, giving $576$ \emph{weight-3} bonds ($X_b X_t X_f + Y_b Y_t X_f$) and no weight-2 bonds.

  \item \textbf{Vertical odd hopping $H_{V,\mathrm{odd}}$} (vertical rows $v \in \{1,3,\ldots,21\}$, $528$ spin-bonds total). The $46\times 11 = 506$ interior bonds are \emph{weight-3}, while the $2\times 11 = 22$ outer-edge bonds ($u=0, 47$) border odd plaquettes and yield $22$ \emph{weight-2} bonds ($X_b X_t + Y_b Y_t$).

  \item \textbf{Merged diagonal layer $H_D(\tau)$} ($N_s = 576$ physical sites). By Eq.~\eqref{eq:diag_terms}, each physical site contributes one two-qubit $Z_{i\uparrow} Z_{i\downarrow}$ interaction term and two single-qubit $Z$ terms ($Z_{i\uparrow}, Z_{i\downarrow}$) into which the time-dependent pinning potential $\tfrac{1}{2}\mu(\tau)(Z_{i\uparrow}+Z_{i\downarrow})$ ($i\in\mathcal{P}$) merges directly without additional entangling gates.
\end{enumerate}\par

All terms within each of these five layers commute pairwise.

In $H_{V,\mathrm{even}}$ and $H_{V,\mathrm{odd}}$, distinct bonds touching the same face qubit both act as $X_f$.

In $H_{H,\mathrm{even}}$ and $H_{H,\mathrm{odd}}$, opposite-spin bonds on the same physical edge anticommute on two occupation qubits ($Z$ versus $X$ or $Y$) and commute on their shared face qubit ($Y_f$ versus $Y_f$), giving $(-1)^2(+1)=+1$, while adjacent rows sharing a face qubit both act as $Y_f$.

The diagonal layer $H_D(\tau)$ is purely diagonal in the $Z$ basis.\par

\subsection{Baseline Pauli-gadget gate counts}

To establish a conservative unoptimized baseline, we first compile each individual Pauli rotation $\exp(-i\tfrac{\theta}{2} P)$ into the logical gate set $\{\mathrm{CZ}, H, S/S^\dagger, R_z(\theta)\}$, where $R_z(\theta) = \exp(-i\tfrac{\theta}{2} Z)$ denotes a non-Clifford rotation and $S = \mathrm{diag}(1, i)$ ($S^\dagger$) denotes a Clifford $\pm\pi/2$ phase gate.

For a single Pauli string $P$ of weight $w = n_X + n_Y + n_Z$ containing $n_X$ factors of $X$, $n_Y$ of $Y$, and $n_Z$ of $Z$, local basis rotations require $2(n_X+n_Y)$ Hadamards and $2n_Y$ Clifford $S/S^\dagger$ gates, parity accumulation and uncomputation require $2(w-1)$ CNOTs, and converting each CNOT via $\mathrm{CNOT}_{c\to t} = H_t\,\mathrm{CZ}_{c,t}\,H_t$ yields the all-to-all neutral-atom baseline cost
\begin{equation}
  N_{\mathrm{CZ}} = 2(w-1), \qquad
  N_H = 2(n_X + n_Y) + 4(w-1), \qquad
  N_{S/S^\dagger} = 2 n_Y, \qquad
  N_{R_z} = 1.
  \label{eq:pauli_cost}
\end{equation}

On the fixed superconducting diamond grid, bulk weight-3 vertical bonds ($b\text{--}f\text{--}t$) and bulk weight-5 horizontal bonds ($u\text{--}f_1\text{--}m\text{--}f_2\text{--}w$) already form connected hardware paths with zero routing SWAPs [Fig.~\ref{fig:sm_arch}(c)].

In the unoptimized baseline, only boundary weight-2 vertical bonds, boundary weight-4 horizontal bonds, and diagonal $Z_{i\uparrow}Z_{i\downarrow}$ terms incur a 2-SWAP routing bracket ($6\;\mathrm{CZ} + 12\;H$) across a shared plaquette center.

Table~\ref{tab:term_gates} lists the resulting per-term baseline counts alongside the optimized simultaneous-diagonalization counts derived in Sec.~\ref{sec:sim_diag}.\par

\begin{table}[t]
\centering
\caption{Per-term logical gate counts in the $\{\mathrm{CZ}, H, S/S^\dagger, R_z(\theta)\}$ basis comparing the unoptimized Pauli-gadget baseline against the SWAP-free simultaneous-diagonalization circuits of Sec.~\ref{sec:sim_diag} and Fig.~\ref{fig:sm_circuits}.

In the optimized compilation, all four hopping classes require zero routing SWAPs on the planar superconducting (SC) diamond grid; for diagonal $Z_{i\uparrow}Z_{i\downarrow}$ terms on SC, the bridge through an adjacent center $c$ costs $4\;\mathrm{CZ}$ for a clean ancilla ($c=|0\rangle$) and $6\;\mathrm{CZ}$ for an arbitrary center state.}
\label{tab:term_gates}
\begin{ruledtabular}
\begin{tabular}{llccccccccc}
  & & \multicolumn{5}{c}{Baseline Pauli gadget} & \multicolumn{4}{c}{Optimized $D^\dagger R D$ (0 SWAPs)} \\
  \cmidrule(lr){3-7}\cmidrule(lr){8-11}
  Term class & Pauli structure & NA CZ & NA $H$ & SC CZ & SC $H$ & $R_z$ & NA CZ & SC CZ & $S/S^\dagger$ & $R_z$ \\
  \hline
  Vert.\ bulk ($w{=}3$)    & $X_b X_t X_f + Y_b Y_t X_f$                              & $8$  & $28$ & $8$  & $28$ & $2$ & $4$ & $6$ & $6$ & $2$ \\
  Vert.\ bdry.\ ($w{=}2$)  & $X_b X_t + Y_b Y_t$                                      & $4$  & $16$ & $10$ & $28$ & $2$ & $2$ & $6^\dagger$ & $6$ & $2$ \\
  Horiz.\ bulk ($w{=}5$)   & $X_u Z_m X_w Y_{f_1}Y_{f_2} + Y_u Z_m Y_w Y_{f_1}Y_{f_2}$ & $16$ & $48$ & $16$ & $48$ & $2$ & $8$ & $14$ & $6$ & $2$ \\
  Horiz.\ bdry.\ ($w{=}4$) & $X_u Z_m X_w Y_f + Y_u Z_m Y_w Y_f$                      & $12$ & $36$ & $18$ & $48$ & $2$ & $6$ & $14^\dagger$ & $6$ & $2$ \\
  Diag.\ site              & $Z_{i\uparrow}Z_{i\downarrow}$ (plus $Z_{i\sigma}$, $i{\in}\mathcal{P}$) & $2$ & $4$ & $8$ & $16$ & $3$ & $2$ & $4 / 6$ & $0$ & $1\,(+2^\ddagger)$ \\
\end{tabular}
\end{ruledtabular}
\vspace{2pt}
\raggedright\footnotesize $^\dagger$Clean odd-plaquette bridge ($c=|0\rangle$); an arbitrary unknown bridge state adds $2\;\mathrm{CZ}$ per complete bracket ($8\;\mathrm{CZ}$ for $w=2$ and $16\;\mathrm{CZ}$ for $w=4$). The joint dual-spin horizontal kernel further lowers the combined two-spin pair cost to $14\;\mathrm{CZ}$ (NA) and $22\;\mathrm{CZ}$ (SC). $^\ddagger$After exact global-phase elimination of uniform $\frac{U}{4}\sum_i(Z_{i\uparrow}+Z_{i\downarrow})$, the two single-qubit $Z$ rotations remain only on the $|\mathcal{P}|=72$ pinned sites.
\end{table}

We discretize the $T = 50\hbar/t$ linear ramp into $M = 500$ symmetric second-order Suzuki--Trotter steps of duration $\Delta\tau = 0.1\hbar/t$~\cite{Childs2021}.

To minimize baseline CZ count across the five commuting layers, we place the two gate-heaviest horizontal hopping layers at the outer and center positions of the symmetric step [Fig.~\ref{fig:sm_arch}(a)],
\begin{align}
  U_2(\tau_k + \Delta\tau, \tau_k)
  &= e^{-i H_{H,\mathrm{odd}}\frac{\Delta\tau}{2}}
     e^{-i H_{V,\mathrm{even}}\frac{\Delta\tau}{2}}
     e^{-i H_{V,\mathrm{odd}}\frac{\Delta\tau}{2}}
     e^{-i H_D(\tau_k^+)\frac{\Delta\tau}{2}} \nonumber\\
  &\quad\times
     e^{-i H_{H,\mathrm{even}}\Delta\tau}
     e^{-i H_D(\tau_k^-)\frac{\Delta\tau}{2}}
     e^{-i H_{V,\mathrm{odd}}\frac{\Delta\tau}{2}}
     e^{-i H_{V,\mathrm{even}}\frac{\Delta\tau}{2}}
     e^{-i H_{H,\mathrm{odd}}\frac{\Delta\tau}{2}},
  \label{eq:trotter_step}
\end{align}
where $\tau_k^\pm = \tau_k + \tfrac{1}{2}\Delta\tau \pm \tfrac{1}{4}\Delta\tau$ or the step midpoint $\tau_k^{\rm mid} = \tau_k + \tfrac{1}{2}\Delta\tau$ (both preserve global second-order accuracy for a linear ramp).

Across $M = 500$ consecutive steps, adjacent outer half-steps merge into full steps, giving layer multiplicities
\begin{equation}
  \bigl(N_{H,\mathrm{odd}},\, N_{H,\mathrm{even}},\, N_{V,\mathrm{even}},\, N_{V,\mathrm{odd}},\, N_D\bigr)
  = (M+1,\, M,\, 2M,\, 2M,\, 2M) = (501,\, 500,\, 1000,\, 1000,\, 1000).
  \label{eq:layer_mults}
\end{equation}

Multiplying the baseline per-term counts by the layer sizes and Eq.~\eqref{eq:layer_mults} yields the baseline totals summarized in Table~\ref{tab:gate_budget}, namely $5{,}041{,}056 \simeq 5.04\times 10^6$ non-Clifford $R_z$ rotations on both platforms, alongside $18{,}552{,}272 \simeq 1.86\times 10^7$ CZ gates on reconfigurable neutral-atom arrays ($9.34\times 10^7$ logical gates total) and $22{,}416{,}536 \simeq 2.24\times 10^7$ CZ gates on fixed superconducting diamond grids ($1.05\times 10^8$ logical gates total, of which $1{,}288{,}088$ routing SWAPs contribute $3{,}864{,}264$ CZ gates).\par

\begin{table}[t]
\centering
\caption{Baseline layer-by-layer logical gate budget for compiling a $T=50\hbar/t$ linear adiabatic ramp into $M=500$ symmetric second-order Trotter steps ($\Delta\tau=0.1\hbar/t$) on an open $24\times 24$ Fermi--Hubbard lattice without peephole cancellation or $T$-gate compression.

Top block gives single-layer counts, and bottom block gives cumulative totals over all $500$ steps under Eq.~\eqref{eq:layer_mults}.}
\label{tab:gate_budget}
\begin{ruledtabular}
\begin{tabular}{lrrrrrrrr}
  Layer (composition) & Mult. & NA CZ & NA $H$ & SC CZ & SC $H$ & $S/S^\dagger$ & Non-Clifford $R_z$ \\
  \hline
  \multicolumn{8}{l}{\textit{Per single layer application (baseline Pauli gadget)}} \\
  $H_{H,\mathrm{odd}}$ ($484$ $w{=}5$, $44$ $w{=}4$)  & $1$    & $8{,}272$  & $24{,}816$ & $8{,}536$  & $25{,}344$ & $6{,}160$ & $1{,}056$ \\
  $H_{H,\mathrm{even}}$ ($528$ $w{=}5$, $48$ $w{=}4$) & $1$    & $9{,}024$  & $27{,}072$ & $9{,}312$  & $27{,}648$ & $6{,}720$ & $1{,}152$ \\
  $H_{V,\mathrm{even}}$ ($576$ $w{=}3$)               & $1$    & $4{,}608$  & $16{,}128$ & $4{,}608$  & $16{,}128$ & $2{,}304$ & $1{,}152$ \\
  $H_{V,\mathrm{odd}}$ ($506$ $w{=}3$, $22$ $w{=}2$)  & $1$    & $4{,}136$  & $14{,}520$ & $4{,}268$  & $14{,}784$ & $2{,}112$ & $1{,}056$ \\
  $H_D(\tau)$ ($576$ sites)                           & $1$    & $1{,}152$  & $2{,}304$  & $4{,}608$  & $9{,}216$  & $0$       & $1{,}728$ \\
  \hline
  \multicolumn{8}{l}{\textit{Cumulative baseline totals over $M=500$ symmetric second-order steps}} \\
  $H_{H,\mathrm{odd}}$                        & $501$  & $4{,}144{,}272$ & $12{,}432{,}816$ & $4{,}276{,}536$ & $12{,}697{,}344$ & $3{,}086{,}160$ & $529{,}056$ \\
  $H_{H,\mathrm{even}}$                       & $500$  & $4{,}512{,}000$ & $13{,}536{,}000$ & $4{,}656{,}000$ & $13{,}824{,}000$ & $3{,}360{,}000$ & $576{,}000$ \\
  $H_{V,\mathrm{even}}$                       & $1000$ & $4{,}608{,}000$ & $16{,}128{,}000$ & $4{,}608{,}000$ & $16{,}128{,}000$ & $2{,}304{,}000$ & $1{,}152{,}000$ \\
  $H_{V,\mathrm{odd}}$                        & $1000$ & $4{,}136{,}000$ & $14{,}520{,}000$ & $4{,}268{,}000$ & $14{,}784{,}000$ & $2{,}112{,}000$ & $1{,}056{,}000$ \\
  $H_D(\tau)$                                 & $1000$ & $1{,}152{,}000$ & $2{,}304{,}000$  & $4{,}608{,}000$ & $9{,}216{,}000$  & $0$             & $1{,}728{,}000$ \\
  \hline
  \textbf{Total (exact)}                      & \textemdash & $\mathbf{18{,}552{,}272}$ & $\mathbf{58{,}920{,}816}$ & $\mathbf{22{,}416{,}536}$ & $\mathbf{66{,}649{,}344}$ & $\mathbf{10{,}862{,}160}$ & $\mathbf{5{,}041{,}056}$ \\
  \textbf{Total (rounded)}                    & \textemdash & $\mathbf{1.86\times 10^7}$ & $\mathbf{5.89\times 10^7}$ & $\mathbf{2.24\times 10^7}$ & $\mathbf{6.66\times 10^7}$ & $\mathbf{1.09\times 10^7}$ & $\mathbf{5.04\times 10^6}$ \\
\end{tabular}
\end{ruledtabular}
\end{table}

\subsection{Simultaneous diagonalization circuits}
\label{sec:sim_diag}

Before compressing the non-Clifford $T$-gate overhead, two exact algebraic simplifications substantially reduce both the rotation count and the entangling-gate count on both hardware platforms, while simultaneously enabling full-layer equal-angle batching.\par

\paragraph{Global-phase elimination.}
From Eq.~\eqref{eq:diag_terms}, the uniform single-qubit $Z$ sum generated by the Hubbard interaction is strictly proportional to the conserved total fermion number $\hat{N}_e = N_s + \frac{1}{2}\sum_{i,\sigma} Z_{i\sigma}$,
\begin{equation}
  \frac{U}{4}\sum_{i=1}^{N_s}\bigl(Z_{i\uparrow} + Z_{i\downarrow}\bigr)
  = \frac{U}{2}\bigl(\hat{N}_e - N_s\bigr).
  \label{eq:global_phase}
\end{equation}

Because every complete hopping bond $c_{i\sigma}^\dagger c_{j\sigma} + c_{j\sigma}^\dagger c_{i\sigma}$ and every diagonal term commutes with $\hat{N}_e$, this operator contributes only a state-independent global phase $e^{-i s U(N_e-N_s)/2}$ within the fixed-$N_e$ sector ($N_e = 504$).

Dropping Eq.~\eqref{eq:global_phase} eliminates all $2(N_s - |\mathcal{P}|) = 1008$ unpinned single-qubit $Z$ rotations in every $H_D$ half-layer ($1{,}008{,}000$ rotations across $1000$ half-layer calls), reducing the total non-Clifford rotation count exactly from $5{,}041{,}056$ to $4{,}033{,}056$.

\begin{figure}[!tbp]
  \centering
  \includegraphics[width=0.96\textwidth]{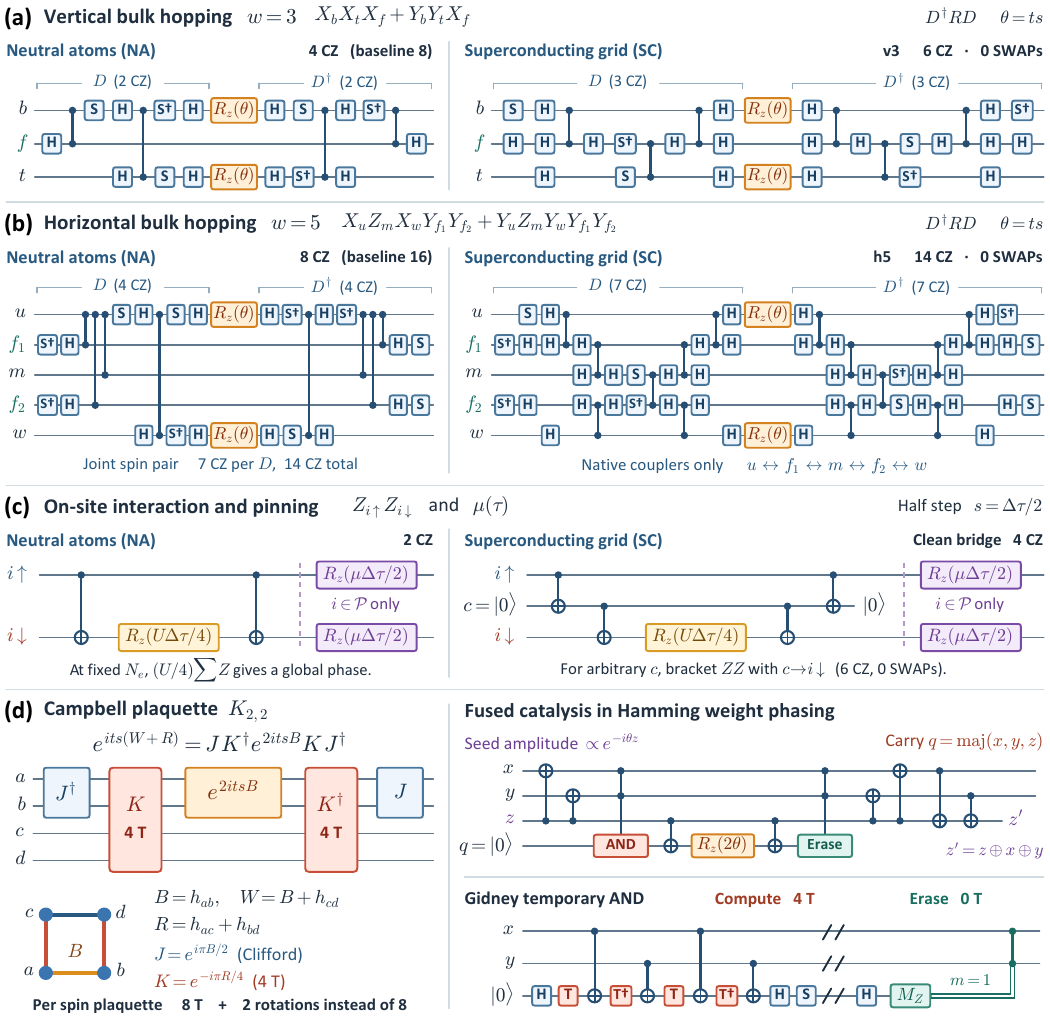}
  \caption{Explicit logical quantum circuits for superconducting and neutral-atom compilation of the Derby--Klassen encoded Hamiltonian on the spin-mode lattice and fault-tolerant $T$-gate compression.

  (a) Weight-3 vertical bulk hopping ($X_b X_t X_f + Y_b Y_t X_f$) compiled via simultaneous diagonalization $D^\dagger R D$ into two parallel equal-angle $R_z(\theta)$ rotations ($\theta = t s$) on endpoints $(b,t)$ with pure-$Z$ face-qubit control, reducing entangling gates to $4\;\mathrm{CZ}$ on neutral atoms (left) and $6\;\mathrm{CZ}$ with zero SWAPs using only native $b\text{--}f\text{--}t$ couplers on the superconducting diamond grid (right).

  (b) Weight-5 horizontal bulk hopping ($X_u Z_m X_w Y_{f_1} Y_{f_2} + Y_u Z_m Y_w Y_{f_1} Y_{f_2}$) compiled via simultaneous diagonalization to $8\;\mathrm{CZ}$ on neutral atoms (left, or $14\;\mathrm{CZ}$ jointly for both spins on a physical edge) and $14\;\mathrm{CZ}$ with zero SWAPs along the native $u\text{--}f_1\text{--}m\text{--}f_2\text{--}w$ coupler chain on superconducting grids (right).

  (c) Diagonal on-site interaction $Z_{i\uparrow}Z_{i\downarrow}$ and pinned-only local potential $R_z(\mu\Delta\tau/2)$ after global-phase elimination of Eq.~\eqref{eq:global_phase}, comparing the $2\;\mathrm{CZ}$ neutral-atom circuit (left) with the SWAP-free $4\;\mathrm{CZ}$ clean-ancilla ($6\;\mathrm{CZ}$ arbitrary-center) superconducting bridge through plaquette center $c$ (right).

  (d) Campbell $2\times 2$ hopping-plaquette reduction $e^{its(W+R)} = J K^\dagger e^{2its B} K J^\dagger$ (left), compressing four spin-matched bonds into $8$ exact $T$ gates plus two $2ts$ rotations, and the fused-catalysis HWP majority cell together with Gidney's $4\;\mathrm{T}$ compute / $0\;\mathrm{T}$ measurement-erasure temporary-AND gadget (right).}
  \label{fig:sm_circuits}
\end{figure}

In each remaining diagonal half-layer of duration $s = \Delta\tau/2$, the $576$ on-site $Z_{i\uparrow}Z_{i\downarrow}$ terms carry rotation angle $\theta_{ZZ} = Us/2 = U\Delta\tau/4 = 0.1\,\mathrm{rad}$, while only the $2|\mathcal{P}| = 144$ spin modes on pinned sites retain single-qubit $Z$ rotations with angle $\theta_{\rm pin}(\tau) = \mu(\tau) s = \mu(\tau)\Delta\tau/2$ [Fig.~\ref{fig:sm_circuits}(c)].\par

\paragraph{Hardware circuit mapping.}
For every hopping bond $h_{ij} = \frac{\eta}{2}(X_i X_j + Y_i Y_j) P_{\rm anc}$ (with $\eta_V = +1$, $P_{\rm anc} = X_f$ vertically and $\eta_H = -1$, $P_{\rm anc} = Z_m Y_{f_1} Y_{f_2}$ horizontally under Gauge~1), the two commuting Pauli strings share identical face and middle-qubit factors and can be simultaneously diagonalized by a single Clifford unitary $D$ such that
\begin{equation}
  D\bigl(X_i X_j P_{\rm anc}\bigr)D^\dagger = \pm Z_i, \qquad
  D\bigl(Y_i Y_j P_{\rm anc}\bigr)D^\dagger = \pm Z_j,
  \label{eq:sim_diag}
\end{equation}
where the signs are chosen via the final single-qubit $S/S^\dagger$ orientations so that all hopping rotations carry the uniform positive angle $\theta = t s$ without extra $X$ gates.

After converting each face qubit once into the $Z$ basis ($H$ for vertical $X_f$, $S^\dagger H$ for horizontal $Y_f$), all face qubits act strictly as diagonal $Z$ controls whose basis states are preserved by the complete $D$ block.

Consequently, distinct vertical bonds touching a shared face qubit commute blockwise and map all $1152$ ($H_{V,\mathrm{even}}$) or $1056$ ($H_{V,\mathrm{odd}}$) hopping rotations onto disjoint occupation-qubit targets simultaneously.\par

Figure~\ref{fig:sm_circuits}(a,b) displays the explicit verified $D^\dagger R D$ circuits for both architectures.

On a reconfigurable neutral-atom array, simultaneous diagonalization reduces the two-qubit cost of every vertical bulk bond from $8$ to $4\;\mathrm{CZ}$ and every horizontal bulk bond from $16$ to $8\;\mathrm{CZ}$.

On a fixed planar superconducting diamond grid, direct path-adapted Clifford circuits (\texttt{v3} along $b\text{--}f\text{--}t$ and \texttt{h5} along $u\text{--}f_1\text{--}m\text{--}f_2\text{--}w$) use exclusively native nearest-neighbor couplers with zero SWAPs, requiring $6\;\mathrm{CZ}$ per vertical bulk bond and $14\;\mathrm{CZ}$ per horizontal bulk bond.

Exhaustive breadth-first search over local-Clifford equivalence classes confirms that these one-way CZ counts ($3\;\mathrm{CZ}$ for \texttt{v3}, $7\;\mathrm{CZ}$ for \texttt{h5}, and $3\;\mathrm{CZ}$ / $7\;\mathrm{CZ}$ for clean-ancilla boundary bridges \texttt{v2} / \texttt{h4}) saturate the path-connectivity lower bound $2d-1$ for distance-$d$ chains under fixed-endpoint $D^\dagger R D$ compilation.

Furthermore, on each physical horizontal edge hosting four adjacent spin modes $(A,B,C,D)$ along the chain $A\text{--}p\text{--}B\text{--}q\text{--}C\text{--}r\text{--}D$, the overlapping spin-$\uparrow$ and spin-$\downarrow$ hopping bonds can be diagonalized jointly into four disjoint targets $\{A,B,C,D\}$ using a single $\mathrm{CZ}_{BC}$ disentangler on neutral atoms ($7\;\mathrm{CZ}$ per $D$, $14\;\mathrm{CZ}$ per dual-spin pair instead of $16$) and a $5\;\mathrm{CZ}$ exchange kernel on $(B,q,C)$ on superconducting grids ($11\;\mathrm{CZ}$ per $D$, $22\;\mathrm{CZ}$ per dual-spin pair instead of $28$).

Finally, for on-site $Z_{i\uparrow}Z_{i\downarrow}$ terms on the superconducting grid [Fig.~\ref{fig:sm_circuits}(c)], bridging $i_\uparrow \leftrightarrow i_\downarrow$ through an adjacent plaquette center $c$ via two CNOTs (when $c=|0\rangle$ is a clean odd-plaquette ancilla) or three CNOTs (for an arbitrary center state) eliminates explicit SWAP brackets and cuts the diagonal layer from $4608$ to $2928\;\mathrm{CZ}$ per application.\par

All single-bond, dual-spin, shared-face, and boundary circuits have been verified by exact dense unitary matrix multiplication (up to $1024\times 1024$ for an open $2\times 2$ spinful encoded patch).

Combining joint dual-spin horizontal compilation with shared face-basis transformations and local peephole cancellation of adjacent self-inverse Clifford gates cuts the total bare (pre-arithmetic) entangling-gate count of Eq.~\eqref{eq:trotter_step} from $18{,}552{,}272$ to $9{,}299{,}608\;\mathrm{CZ}$ ($-49.9\%$) on neutral atoms and from $22{,}416{,}536$ to $15{,}629{,}808\;\mathrm{CZ}$ ($-30.3\%$) on superconducting grids, while simultaneously preparing full-layer equal-angle rotation batches on disjoint target qubits.\par

\subsection{Compressed \texorpdfstring{$T$}{T}-gate budget}
\label{sec:tgate_compression}

In fault-tolerant architectures such as surface-code superconducting processors and fault-tolerant neutral-atom arrays, non-Clifford $T$ (or CCZ) magic-state consumption dominates execution cost.

We now quantify the exact $T$-gate count of the $24\times 24$ adiabatic ramp across a hierarchy of fault-tolerant compilation stages, using certified explicit Clifford+$T$ synthesis sequences rather than asymptotic approximations alone.\par

\paragraph{Rotation synthesis convention.}
We enforce a total full diamond-norm synthesis error budget $\|\mathcal{E} - \mathcal{U}\|_\diamond \le \varepsilon_{\rm syn}$ with $\varepsilon_{\rm syn} \in \{10^{-2}, 10^{-3}\}$ (corresponding to total variation distance at most $\varepsilon_{\rm syn}/2$ for any final observable).

When $R$ distinct arbitrary-angle rotation locations remain in the circuit, we allocate a uniform per-location diamond-norm tolerance $\delta = \varepsilon_{\rm syn}/R$, guaranteeing total error at most $R\delta = \varepsilon_{\rm syn}$ by subadditivity of the diamond norm.

For each distinct rotation angle we generate and certify explicit gate words using 192-bit fixed-point arithmetic under three synthesis methods, namely deterministic ancilla-free Ross--Selinger (\texttt{gridsynth}) compilation~\cite{Ross2016} (per-gate spectral tolerance $\eta = \delta/2$), Campbell randomized unitary mixing over four $S^j$-twirled pairs~\cite{Campbell2017}, and single-ancilla measurement-assisted mixed-fallback synthesis~\cite{Kliuchnikov2023} (reporting both expected $T$-count and worst-case branch cap, together with the published asymptotic mixed-fallback scaling $0.53\log_2(1/\delta)+4.86$ of Ref.~\cite{Kliuchnikov2023} for comparison).\par

Without batching tricks, directly synthesizing all $5{,}041{,}056$ baseline rotations requires $\delta \simeq 1.98\times 10^{-9}$ ($\varepsilon_{\rm syn}=10^{-2}$) or $1.98\times 10^{-10}$ ($10^{-3}$), costing $475{,}873{,}824$ ($518{,}653{,}440$) deterministic $T$ gates, or an expected $115{,}786{,}997$ ($121{,}841{,}226$) $T$ gates under mixed-fallback synthesis.

Removing the conserved global phase [Eq.~\eqref{eq:global_phase}] lowers these direct-synthesis counts to $372{,}575{,}616$ ($415{,}698{,}048$) deterministic $T$ gates and $93{,}145{,}592$ ($98{,}454{,}815$) mixed-fallback $T$ gates.\par

\paragraph{Hamming-weight phasing.}
Within each commuting layer, every target qubit in a batch of size $n$ undergoes the same rotation $R_z(\theta)$, imparting phase $e^{-in\theta/2} e^{i\theta W}$ determined solely by the integer Hamming weight $W = \sum_{j=1}^{n} x_j$~\cite{Kivlichan2020}.

Reducing the $n$ input bits via columns of full adders ($3\to 2$) and half adders ($2\to 2$) into a binary register of $b = \lfloor\log_2 n\rfloor + 1$ bits requires exactly
\begin{equation}
  A(n) = \sum_{j\ge 1}\left\lfloor \frac{n}{2^j}\right\rfloor = n - \mathrm{wt}(n)
  \label{eq:hwp_and}
\end{equation}
temporary logical AND computations, where $\mathrm{wt}(n)$ denotes the binary popcount of $n$~\cite{Kivlichan2020,Campbell2022}.

Implementing each temporary AND with Gidney's measurement-assisted uncomputation gadget~\cite{Gidney2018} [Fig.~\ref{fig:sm_circuits}(d), bottom right] consumes $4\;T$ gates during computation and $0\;T$ gates during erasure ($H$, $Z$-basis measurement, and a conditional $\mathrm{CZ}$ upon outcome $m=1$), yielding a per-batch non-Clifford cost of $4A(n)$ arithmetic $T$ gates plus only $b$ arbitrary-angle rotations $R_z(2^r\theta)$ ($r = 0,\ldots,b-1$).

For the batch sizes occurring on the $24\times 24$ lattice ($n = 1152, 1056, 576, 144$), Eq.~\eqref{eq:hwp_and} gives $A = 1150, 1054, 574, 142$ and $b = 11, 11, 10, 8$, respectively.

Across all $500$ steps of Eq.~\eqref{eq:trotter_step}, standard HWP collapses $4{,}033{,}056$ arbitrary rotations into $A = 4{,}023{,}054$ temporary ANDs and only $R = 51{,}011$ residual $R_z$ syntheses, cutting deterministic $T$-count by $24\times$ to $19{,}773{,}012$ ($20{,}277{,}851$ at $\varepsilon_{\rm syn}=10^{-3}$).

Reordering Eq.~\eqref{eq:trotter_step} so that the two largest-batch layers ($H_{V,\mathrm{even}}$ and $H_{H,\mathrm{even}}$, each with $1152$ targets) occupy the outer ($501\times$) and center ($500\times$) positions saves an additional $47{,}904$ rotations and temporary ANDs ($A = 3{,}975{,}150$), reaching $19{,}581{,}396$ ($20{,}086{,}235$) deterministic $T$ gates and $16{,}810{,}347$ ($16{,}947{,}234$) mixed-fallback $T$ gates.\par

\paragraph{Phase-gradient catalysis.}
To suppress the remaining $51{,}011$ arbitrary-angle syntheses, we combine generalized phase-gradient catalysis~\cite{Sanders2020,Kan2025} directly with the final adder of each bit column [Fig.~\ref{fig:sm_circuits}(d), top right].

Let $|\gamma_d(\theta)\rangle = 2^{-d/2}\sum_{y=0}^{2^d-1} e^{-i\theta y}|y\rangle$ be a reusable catalyst register whose $r$-th qubit carries amplitude $e^{-i 2^r\theta z_r}$.

After reducing a weight-$2^r$ column to at most two data bits $(x,y)$, combining them with the corresponding seed qubit $z$ via $x+y+z = (x\oplus y\oplus z) + 2\,\mathrm{maj}(x,y,z)$ emits a carry qubit $q = \mathrm{maj}(x,y,z)$ that enters the next weight-$2^{r+1}$ column while leaving the updated seed $z' = z\oplus x\oplus y$ in the exact same phase-gradient state after $q$ is erased.

Each fused column therefore costs $\lceil m/2\rceil$ temporary ANDs, leaving only a single top-column overflow rotation $R_z(2^d\theta)$ per batch instead of $b$ rotations (plus a one-time preparation of the $12$ constant-angle seed qubits shared across all $500$ steps).

For the time-dependent linear pinning potential $\mu(\tau_k^{\rm mid})$, the midpoint angle advances by a constant increment $\Delta\theta = -2/2000\,\mathrm{rad}$ per step; maintaining an $8$-qubit moving catalyst seed $|\gamma_8(\theta_k)\rangle$ and advancing it between consecutive steps via an $8$-qubit fixed-increment catalyst $|\gamma_8(-\Delta\theta)\rangle$ costs only $8$ temporary ANDs and one overflow rotation per step (with zero updates needed between the two identical midpoint half-steps of a given iteration).

Under the literal layer order of Eq.~\eqref{eq:trotter_step} with midpoint sampling (\texttt{500 literal}), fused catalysis reduces the number of synthesized rotations from $51{,}011$ down to $R = 5{,}528$ and lowers deterministic $T$-count to $16{,}545{,}982$ ($16{,}595{,}108$ at $10^{-3}$), or $16{,}360{,}354$ ($16{,}409{,}480$) under the even-layer placement (\texttt{500 even}).\par

\paragraph{Plaquette-block decomposition.}
A further dramatic compression exploits the exact physical-subspace commutation $[H_{H,p}, H_{V,q}] = 0$ between any horizontal hopping matching ($p\in\{\mathrm{even},\mathrm{odd}\}$) and any vertical hopping matching ($q\in\{\mathrm{even},\mathrm{odd}\}$).

Within each single-spin sector, the single-particle matrices $A_p \otimes I_y$ and $I_x \otimes B_q$ commute directly under zero magnetic flux, and full $1024\times 1024$ matrix checks on an open $2\times 2$ spinful Derby--Klassen patch confirm that $[H_{H,p}, H_{V,q}] = 0$ identically on the physical stabilizer subspace (while failing outside the code space).

Partitioning the lattice into disjoint $2\times 2$ spin-matched plaquettes $K_{2,2}$ with corners $(a,b,c,d)$ and defining $B = h_{ab}$, $W = h_{ab}+h_{cd}$, $R = h_{ac}+h_{bd}$, $J = e^{i\pi B/2}$ (Clifford), and $K = e^{-i\pi R/4}$ ($4$ exact $T$ gates per spin plaquette), the bipartite plaquette identity of Ref.~\cite{Campbell2022} yields [Fig.~\ref{fig:sm_circuits}(d), left]
\begin{equation}
  e^{i t s (W + R)} = J K^\dagger e^{2 i t s B} K J^\dagger,
  \label{eq:plaquette_id}
\end{equation}
replacing four hopping bonds ($8$ arbitrary rotations) with $8$ exact $T$ gates in $(K, K^\dagger)$ plus only $2$ rotations of doubled angle $2ts$ on the bottom bond $B$.

On the open $24\times 24$ lattice, three plaquette parities occur, namely even--even ($B_{ee}$, $144$ physical plaquettes, $0$ residual dimers, $2304$ exact $T$s and $576$ doubled-angle targets), odd--odd ($B_{oo}$, $121$ physical plaquettes, $44$ open-edge dimers, $1936$ exact $T$s, $484$ doubled-angle and $176$ single-angle targets), and odd--even ($B_{oe}$, $132$ physical plaquettes, $24$ edge dimers, $2112$ exact $T$s, $528$ doubled-angle and $96$ single-angle targets).

\begin{figure}[!tbp]
  \centering
  \includegraphics[width=\textwidth]{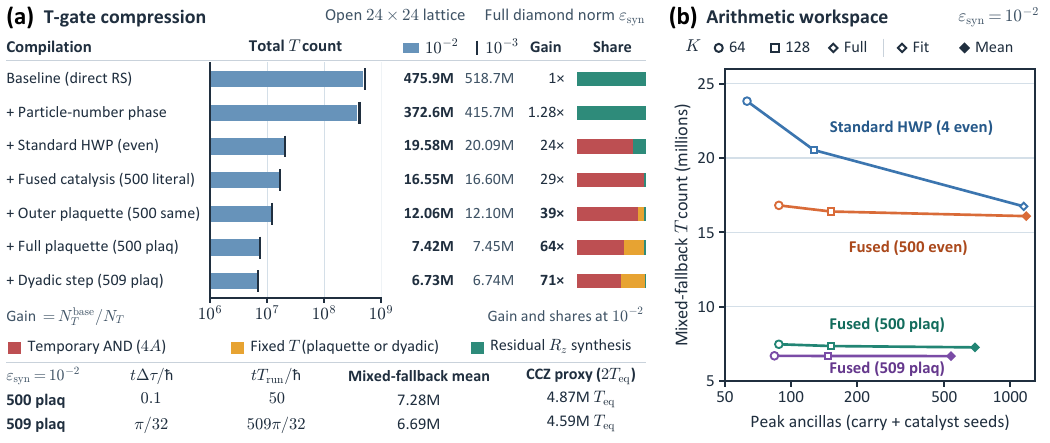}
  \caption{Quantitative fault-tolerant $T$-gate compression and arithmetic-workspace trade-off for the open $24\times 24$ Fermi--Hubbard ramp.

  (a) Cumulative reduction of total deterministic $T$-gate count across seven compilation stages under full diamond-norm synthesis budgets $\varepsilon_{\rm syn} = 10^{-2}$ (bars and bold values) and $10^{-3}$ (dark markers and secondary values), together with compression gain relative to the baseline and fractional breakdown into temporary-AND $T$s ($4A$), fixed exact $T$s (Campbell plaquettes and dyadic terminations), and residual $R_z$ synthesis.

  The inset table summarizes mixed-fallback expected $T$-counts and CCZ-factory $2T_{\rm eq}$ proxies for \texttt{500 plaq} and \texttt{509 plaq}.

  (b) Total mixed-fallback $T$-count ($\varepsilon_{\rm syn}=10^{-2}$) versus peak arithmetic ancilla qubits (carry plus catalyst seeds) across chunk sizes $K=64$, $128$, and full-layer batching, illustrating that fused catalysis remains nearly flat in $T$-count even at modest workspace overhead ($88$ ancillas at $K=64$).}
  \label{fig:sm_tgate}
\end{figure}

Combining Eq.~\eqref{eq:plaquette_id} with fused catalysis yields three concrete operating points [Fig.~\ref{fig:sm_tgate}(a) and Table~\ref{tab:tgate_cascade}].\par

\begin{enumerate}
  \item \textbf{Exact literal unitary (\texttt{500 same})}. In Eq.~\eqref{eq:trotter_step}, the outermost layers $H_{H,\mathrm{odd}}$ and $H_{V,\mathrm{even}}$ commute and form $B_{oe}$ ($501$ applications, comprising $2$ half-steps and $499$ merged full steps) without changing the discrete Trotter operator at all.

  This exact compilation requires $A = 2{,}677{,}118$ temporary ANDs, $1{,}058{,}112$ exact plaquette $T$s, and $R = 4{,}528$ residual syntheses, giving \textbf{$12{,}057{,}358$} ($\varepsilon_{\rm syn}=10^{-2}$) and \textbf{$12{,}098{,}484$} ($10^{-3}$) deterministic $T$ gates, or \textbf{$11{,}841{,}533$} ($11{,}847{,}437$) expected mixed-fallback $T$ gates ($39\times$--$43\times$ compression over baseline).

  \item \textbf{Plaquette-reordered second-order step (\texttt{500 plaq})}. Reordering the five layers into the symmetric second-order schedule $B_{ee}[\Delta\tau/2]\,H_U[\Delta\tau/2]\,B_{oo}[\Delta\tau]H_{\rm pin}[\Delta\tau]\,H_U[\Delta\tau/2]\,B_{ee}[\Delta\tau/2]$ at identical $T=50\hbar/t$, $M=500$, and $\Delta\tau=0.1\hbar/t$ [Fig.~\ref{fig:sm_arch}(a), bottom] converts every hopping layer into plaquette blocks ($501\times B_{ee}$, $500\times B_{oo}$).

  Moreover, because every bond in $B_{oo}$ connects sites with identical pinning indicators for our $2\times 2$ block pattern, $[H_{\rm pin}, B_{oo}] = 0$ holds identically and merges the two pinning half-steps into a single full step per iteration (and the four uncoupled open-corner sites likewise merge their two $H_U$ half-steps).

  This reduces the circuit to $A = 1{,}276{,}070$ temporary ANDs, $2{,}122{,}304$ exact plaquette $T$s, and only $R = 3{,}027$ residual syntheses, reaching \textbf{$7{,}418{,}336$} ($10^{-2}$) and \textbf{$7{,}449{,}688$} ($10^{-3}$) deterministic $T$ gates, or \textbf{$7{,}276{,}492$} ($7{,}282{,}408$) expected mixed-fallback $T$ gates ($64\times$--$70\times$ compression).

  Because reordering changes subleading finite-$\Delta\tau$ commutators while keeping the same formal second-order scaling, verifying its finite-step accuracy on benchmark ladders is straightforward.

  \item \textbf{Dyadic step size (\texttt{509 plaq})}. Adjusting the step size slightly from $\Delta\tau = 0.1\hbar/t$ to the dyadic rational $\Delta\tau = \pi/(32t) \simeq 0.098175\hbar/t$ ($M = 509$ steps, total duration $T_{\rm run} = 509\pi/(32t) \simeq 49.971\hbar/t$) sets every static hopping and interaction angle to an exact binary fraction $2\pi/2^k$ ($k\in\{5,6,7\}$).

  Terminating the fused adder at column $d = k-3$ turns all remaining top-column carries into exact $T$ gates (with higher columns reducing to free Clifford $S$ or $Z$ gates~\cite{Kliuchnikov2013}), leaving only $R = 1{,}035$ residual syntheses ($3$ static phase-gradient seeds plus the moving pinning register).

  The total $T$-count drops further to \textbf{$6{,}734{,}761$} ($10^{-2}$) and \textbf{$6{,}742{,}601$} ($10^{-3}$) deterministic $T$ gates, or \textbf{$6{,}690{,}374$} ($6{,}691{,}798$) expected mixed-fallback $T$ gates ($71\times$--$77\times$ compression).
\end{enumerate}\par

\begin{table}[!tbp]
\centering
\caption{Exact cumulative $T$-gate compression for the open $24\times 24$ lattice ($T=50\hbar/t$, $M=500$, $\Delta\tau=0.1\hbar/t$, except \texttt{509 plaq} with $\Delta\tau=\pi/(32t)$ and $T_{\rm run}=49.971\hbar/t$).

Here $R$ is the number of residual arbitrary-angle syntheses, $A$ is the number of Gidney temporary-AND compute/erase pairs (contributing $4A$ arithmetic $T$ gates), and $D_T$ is the exact fixed $T$-count from Campbell plaquettes and dyadic top-column terminations.

Deterministic Ross--Selinger (Det.\ RS) and mixed-fallback (Mix-FB) columns are evaluated from explicit certified Clifford+$T$ gate sequences satisfying the stated full diamond-norm budget $\varepsilon_{\rm syn}$.}
\label{tab:tgate_cascade}
\footnotesize
\setlength{\tabcolsep}{3.5pt}
\begin{ruledtabular}
\begin{tabular}{lrrrrrrr}
  Stage & $R$ & $A$ (ANDs) & $D_T$ & RS ($10^{-2}$) & RS ($10^{-3}$) & Mix-FB ($10^{-2}$) & Mix-FB ($10^{-3}$) \\
  \hline
  0. Baseline (direct RS)             & $5{,}041{,}056$ & $0$           & $0$           & $475{,}873{,}824$ & $518{,}653{,}440$ & $115{,}786{,}997$ & $121{,}841{,}226$ \\
  1. Global-phase elimination         & $4{,}033{,}056$ & $0$           & $0$           & $372{,}575{,}616$ & $415{,}698{,}048$ & $93{,}145{,}592$  & $98{,}454{,}815$  \\
  2. Even-layer placement (\texttt{Ve}/\texttt{He}) & $3{,}985{,}152$ & $0$           & $0$           & $363{,}508{,}416$ & $407{,}158{,}176$ & $91{,}948{,}596$  & $97{,}145{,}201$  \\
  3. Standard HWP (original order)    & $51{,}011$      & $4{,}023{,}054$ & $0$         & $19{,}773{,}012$  & $20{,}277{,}851$  & $17{,}001{,}963$  & $17{,}138{,}850$  \\
  4. Standard HWP (even placement)    & $51{,}011$      & $3{,}975{,}150$ & $0$         & $19{,}581{,}396$  & $20{,}086{,}235$  & $16{,}810{,}347$  & $16{,}947{,}234$  \\
  5. Fused catalysis (\texttt{500 literal})  & $5{,}528$       & $4{,}047{,}552$ & $0$         & $16{,}545{,}982$  & $16{,}595{,}108$  & $16{,}281{,}239$  & $16{,}288{,}448$  \\
  6. Fused catalysis (\texttt{500 even})     & $5{,}528$       & $4{,}001{,}145$ & $0$         & $16{,}360{,}354$  & $16{,}409{,}480$  & $16{,}095{,}611$  & $16{,}102{,}820$  \\
  7. Outer plaquette (\texttt{500 same})     & $4{,}528$       & $2{,}677{,}118$ & $1{,}058{,}112$ & $12{,}057{,}358$ & $12{,}098{,}484$ & $11{,}841{,}533$ & $11{,}847{,}437$ \\
  8. Full plaquette (\texttt{500 plaq})      & $3{,}027$       & $1{,}276{,}070$ & $2{,}122{,}304$ & $7{,}418{,}336$  & $7{,}449{,}688$  & $7{,}276{,}492$  & $7{,}282{,}408$  \\
  9. Dyadic step (\texttt{509 plaq})         & $1{,}035$       & $1{,}073{,}540$ & $2{,}380{,}352$ & $6{,}734{,}761$  & $6{,}742{,}601$  & $6{,}690{,}374$  & $6{,}691{,}798$  \\
\end{tabular}
\end{ruledtabular}
\end{table}

\paragraph{Factory and workspace overheads.}
When magic-state factories directly distill $|CCZ\rangle$ states~\cite{Gidney2019}, each temporary AND consumes one CCZ rather than four $T$ states, splitting the non-Clifford budget into $(A\;\mathrm{CCZ},\;D_T + N_{T,{\rm synth}}\;T)$.

For \texttt{500 plaq} ($\varepsilon_{\rm syn}=10^{-2}$, deterministic RS), this gives $1{,}276{,}070\;\mathrm{CCZ}$ plus $2{,}314{,}056\;T$ gates, corresponding to an effective factory proxy of $4.87\times 10^6\;T_{\rm eq}$ under the catalyzed conversion scale $1\;\mathrm{CCZ} \approx 2\;T_{\rm eq}$~\cite{Gidney2019} ($4.59\times 10^6\;T_{\rm eq}$ for \texttt{509 plaq}).

Table~\ref{tab:workspace_clifford} summarizes the arithmetic workspace ancillas, logical $T$-depth (using Gidney's depth-2 temporary-AND variant), and complete logical Clifford counts for the primary compressed compilations.

Notably, full-layer plaquette batching reduces not only the $T$-count but also the peak arithmetic workspace (from $1181$ ancillas in \texttt{500 same} to $690$ in \texttt{500 plaq} and $536$ in \texttt{509 plaq}, giving total logical footprints of $2383$ and $2229$ qubits on neutral atoms).

Moreover, dividing each equal-angle batch into smaller chunks of size $K=64$ or $128$ [Fig.~\ref{fig:sm_tgate}(b)] reveals an important practical advantage of fused catalysis over plain HWP.

While chunking standard HWP to $K=64$ increases its mixed-fallback $T$-count by $+42\%$ (from $16.75\text{M}$ to $23.82\text{M}$), fused catalysis keeps the $T$-count nearly invariant ($7.49\text{M}$ at $88$ ancillas versus $7.28\text{M}$ at $690$ ancillas for \texttt{500 plaq}, and $6.71\text{M}$ at $84$ ancillas versus $6.69\text{M}$ at $536$ ancillas for \texttt{509 plaq}).

Finally, while the bare Derby--Klassen basis-change circuits in Fig.~\ref{fig:sm_circuits} respect exact nearest-neighbor connectivity on the fixed superconducting diamond grid with zero SWAPs, executing global HWP adders across the full $24\times 24$ lattice introduces nonlocal connectivity between spatially separated target qubits and the arithmetic register.

On reconfigurable neutral-atom arrays, parallel tweezer shuttling accommodates these arithmetic interactions natively; on fixed planar superconducting grids, bounding the routing overhead in practice requires either small localized HWP chunks (such as $K=64$), lattice-surgery multi-qubit Pauli measurements, or dedicated arithmetic bus lanes alongside full fault-tolerant architecture modeling~\cite{Kivlichan2020,BaySmidt2025,Kan2025}.\par

\begin{table}[!tbp]
\centering
\caption{Complete logical resource summary for the primary compressed $24\times 24$ compilations at $\varepsilon_{\rm syn} = 10^{-2}$ (deterministic RS).

Arithmetic ancillas list peak carry qubits plus catalyst seeds; logical $T$-depth assumes parallel temporary-AND rounds (depth-2 AND cell) and serial synthesis words; logical CZ bounds include conditional erasure CZs without planar arithmetic SWAP routing.}
\label{tab:workspace_clifford}
\footnotesize
\setlength{\tabcolsep}{3.5pt}
\begin{ruledtabular}
\begin{tabular}{lrrrrrrr}
  Route & Det.\ $T$ & CCZ + $T$ ($2T_{\rm eq}$ proxy) & Ancillas (carry+seed) & $T$-depth & NA CZ & SC CZ & NA / SC Clifford \\
  \hline
  \texttt{500 literal} & $16{,}545{,}982$ & $4.05\text{M} + 0.36\text{M}$ ($8.45\text{M}$) & $1153 + 28 = 1181$ & $770{,}854$ & $69.8\text{M}$ & $76.1\text{M}$ & $227.5\text{M}$ / $249.1\text{M}$ \\
  \texttt{500 same}    & $12{,}057{,}358$ & $2.68\text{M} + 1.35\text{M}$ ($6.70\text{M}$) & $1153 + 28 = 1181$ & $612{,}848$ & $50.1\text{M}$ & $56.9\text{M}$ & $167.6\text{M}$ / $191.5\text{M}$ \\
  \texttt{500 plaq}    & $7{,}418{,}336$  & $1.28\text{M} + 2.31\text{M}$ ($4.87\text{M}$) & $663 + 27 = 690$   & $394{,}816$ & $30.1\text{M}$ & $37.4\text{M}$ & $106.8\text{M}$ / $133.2\text{M}$ \\
  \texttt{509 plaq}    & $6{,}734{,}761$  & $1.07\text{M} + 2.44\text{M}$ ($4.59\text{M}$) & $517 + 19 = 536$   & $170{,}226$ & $27.3\text{M}$ & $34.8\text{M}$ & $98.2\text{M}$ / $125.1\text{M}$ \\
\end{tabular}
\end{ruledtabular}
\end{table}

\endlinechar=13\relax
\clearpage
\bibliography{references}